\pdfoutput=1
\documentclass{jpp}

\usepackage[utf8]{inputenc}
\usepackage[T1]{fontenc}
\usepackage{CJKutf8}

\usepackage[hidelinks]{hyperref}

\usepackage{amsmath, bm, booktabs, graphicx, tikz, ulem, siunitx, xcolor, array, tabularx, pdflscape, rotating}
\makeatletter
\let\GKtextsout\sout
\newcommand{\GKmathsout}[2]{\mbox{\GKtextsout{$\m@th#1#2$}}}
\DeclareRobustCommand{\sout}[1]{%
  \ifmmode\mathpalette\GKmathsout{#1}%
  \else\GKtextsout{#1} \fi}
\makeatother
\usetikzlibrary{patterns, shapes.geometric, arrows.meta, positioning, calc}

\definecolor{ink}{HTML}{1E2A33}
\definecolor{slate}{HTML}{3C4A55}
\definecolor{rdB}{HTML}{9E3A31} \definecolor{rdG}{HTML}{F4DBD7} \definecolor{rdN}{HTML}{FAE9E6}
\definecolor{f2B}{HTML}{2E6B4E} \definecolor{f2G}{HTML}{D8EADF} \definecolor{f2N}{HTML}{EAF4EE}
\definecolor{blB}{HTML}{27547F} \definecolor{blG}{HTML}{D6E3F0} \definecolor{blN}{HTML}{E9F1F8}
\definecolor{muF}{HTML}{F1F1F1} \definecolor{muB}{HTML}{9AA0A6} \definecolor{muT}{HTML}{6B6B6B}

\title{Gyrokinetics in an inhomogeneous solar wind}

\author{
    Vincent David\aff{1} \corresp{\email{vincent.david@dartmouth.edu}},
    Toby Adkins\aff{2,3,4},
    Jonathan Squire\aff{5},
    Evan L. Yerger\aff{6,7}
    and Muni Zhou\aff{1} \corresp{\email{muni.zhou@dartmouth.edu}}
}
\affiliation{
    \aff{1}Department of Physics and Astronomy, Dartmouth College, Hanover, NH 03755, USA
    \aff{2}Princeton Plasma Physics Laboratory, Princeton, New Jersey, 08540, USA
    \aff{3}School of Physics \& Astronomy, The University of Edinburgh, Edinburgh, EH9 3FD, UK
    \aff{4}School of Mathematics, The University of Edinburgh, Edinburgh, EH9 3FD, UK
    \aff{5}Department of Physics, University of Otago, Dunedin, 9016, New Zealand
    \aff{6}Space Science Center, University of New Hampshire, Durham, NH 03824, USA
    \aff{7}Space Sciences Laboratory, University of California, Berkeley CA, USA
}

\usetikzlibrary{fadings}
\definecolor{myRed}{rgb}{.84,0,.08}
\definecolor{myBlue}{rgb}{.11,.43,.95}

\newcommand{\turbavg}[1]{\left\langle #1 \right\rangle_{\mathrm{turb}}}
\newcommand{\perpavg}[1]{\left\langle #1 \right\rangle_\perp}

\newcommand{\Ringavg}[1]{\left\langle #1 \right\rangle_{\Rs}}
\newcommand{\ringavg}[1]{\left\langle #1 \right\rangle_{\boldsymbol{r}}}
\newcommand{\vth}[1]{v_{\mathrm{th}{#1}}}
\newcommand{\vecb}[0]{\mathbf{b}}
\newcommand{\unitvec}[1]{\mathbf{e}_{#1}}

\newcommand{\pd}[2]{\frac{\partial #1}{\partial #2}}
\newcommand{\pD}[1]{\frac{\mathrm{D} #1}{\mathrm{D} t}}
\newcommand{\dt}[1]{\frac{\mathrm{d} #1}{\mathrm{d} t}}
\newcommand{\Curl}[1]{\bnabla \times #1}
\newcommand{\Div}[1]{\bnabla \cdot #1}
\newcommand{\DeltaEff}[0]{\Delta_s^{\rm eff}}
\newcommand{\TperpEff}[0]{T_{\perp s}^{\rm eff}}
\newcommand{\TparaEff}[0]{T_{\| s}^{\rm eff}}
\newcommand{\dd}[0]{\mathrm{d}}
\newcommand{\bkappa}[0]{\boldsymbol{\kappa}}
\newcommand{\taub}[0]{\tau_{\rm b}}
\newcommand{\absOmega}[1]{\left\vert \Omega_{#1} \right\vert }
\newcommand{\intw}[0]{\int \dd^3 \boldsymbol{w} \,}
\newcommand{\Rs}[0]{\boldsymbol{R}_s}

\begin{document}
\maketitle

\begin{abstract}
How turbulent heating is partitioned in weakly collisional plasmas remains an open question.
Despite extensive efforts to predict the ion-to-electron and perpendicular-to-parallel heating ratios in the solar wind and other astrophysical plasmas, most studies assume slab or other idealized geometries that can omit the effects of large-scale gradients on the turbulence itself.
In this work, we focus on low-frequency turbulence and generalize existing gyrokinetic theory to arbitrary magnetic geometry.
We separate plasma dynamics into a prescribed, stationary equilibrium sustained by a source term, and turbulent fluctuations evolving within that equilibrium.
While our primary motivation is the solar wind, this model applies more generally to low-frequency plasma turbulence.
The resulting equations make explicit how equilibrium gradients and magnetic geometry enter the turbulent dynamics, and hence how they can affect the partition of turbulent heating.
In appropriate limits, they recover known slab and rotating-tokamak gyrokinetics and, for an expanding flux tube, yield a reduced model that extends inhomogeneous turbulence to the ion Larmor scale.
\end{abstract}

%=====================
\section{Introduction}
\label{sec:Intro}
%=====================

Understanding how turbulence modifies the thermodynamics of astrophysical plasmas, such as the solar wind, requires connecting the associated turbulent cascade --- the transfer of fluctuation energy from large to ever smaller scales, where it is ultimately dissipated --- to the plasma equilibrium through which it propagates \citep{Breech_2009, Cranmer_2009}.
Turbulence heats the plasma via mechanisms that depend on many parameters \citep{Parashar_2018, Franci_2016, Hadid_2017}, but a central question remains unanswered: how is the turbulent cascade affected by the large-scale equilibrium, and how does this affect the energy partition between species and between parallel and perpendicular motions \citep{Cranmer_2009_heating, Chandran_2010, Hellinger_2013, Valentini_2016, Squire_2023, Howes_2024}.
In situ measurements reveal a predominantly Alfvénic, low-frequency cascade extending from magnetohydrodynamic (MHD) scales to ion and electron ones \citep{Coleman_1968, Belcher_1969_JGR, Tu_1995, Goldstein_1995, SorrisoValvo_2007, Sahraoui_2009, Alexandrova_2012, Chen_2013, Mondal_2026}.
Therefore, we develop a gyrokinetic framework to study how a prescribed equilibrium background and magnetic geometry modify low-frequency turbulence.

The equilibrium background can affect the turbulent cascade in several ways.
First, density, temperature, magnetic-field strength, flow speed, and magnetic geometry vary strongly as the solar wind expands \citep{Parker_1958_ApJ, Hundhausen_1972, Marsch_2006, Cranmer_2019, Verscharen_2019}.
These effects are strongly intertwined, and each can significantly affect solar wind thermodynamics.
For instance, variation of the Alfvén speed \citep{Alfven_1942} along the magnetic field causes outward-propagating waves to partially reflect as they propagate, generating counterpropagating fluctuations that mediate their cascade \citep{Velli_1989, Dmitruk_2002, Chandran_2019}.
This reflection process correlates both Alfvénic populations, so a large imbalance need not imply an inefficient cascade \citep{Meyrand_2025}.
More generally, perpendicular inhomogeneity and magnetic geometry can alter wave propagation and energy transfer.
The former enables phase mixing \citep{Heyvaerts_1983}, resonant absorption \citep{Lee_1986, Davila_1987}, and a unidirectional cascade of MHD waves \citep{Magyar_2019}.
Magnetic curvature can couple together Alfvénic and slow modes \citep{Southwood_1985}, and irregular field-line geometry can deform wave packets and enhance dissipation \citep{Similon_1989}.
Recently, \citet{Squire_2026} developed a reduced-MHD \citep[RMHD;][]{Kadomtsev_1974, Strauss_1976} transport theory for general geometry, incorporating the generation of slow and entropy fluctuations from background inhomogeneity and additional compressive feedback through magnetic curvature and an effective perpendicular gravity.
Their theory also identifies reflection driven by field-line squashing, characterized geometrically by \citet{Titov_2002}, which can operate even where field-aligned Alfvén-speed gradients are weak.
All these effects point to the underestimated importance of retaining a more realistic geometry to advance understanding and prediction of solar wind thermodynamics.

These effects matter for heating because the fate of turbulent energy at kinetic scales depends on at least two properties of the cascade that the background can modify: the ratio of compressive to Alfvénic fluctuations, and the imbalance between energies of counterpropagating Alfvénic fluctuations.
In the low-beta limit --- more relevant for the young solar wind --- numerical experiments show that compressive fluctuations provide an efficient ion-heating channel, with the ratio of the ion-to-electron heating rates increasing with the ratio of compressive-to-Alfvénic modes \citep{Schekochihin_2019, Kawazura_2020}.

Remaining in the low-beta limit, Alfvénic imbalance can also affect the heating partition by changing how energy moves through the cascade.
Strongly imbalanced turbulence can inhibit the cascade of a substantial fraction of the injected energy to subion scales \citep{Meyrand_2021, Squire_2022, Adkins_2024, Adkins_2025}, with the blocked energy accumulating around the ion gyroscale until the fluctuation amplitude becomes large enough to trigger ion-cyclotron instabilities \citep{Squire_2023, Bowen_2024, Zhao_2026}.
This mechanism is thought to explain the steep ion-scale transition range observed in the solar wind \citep{Huang_2021, Bowen_2024, McIntyre_2025}.
Because the imbalance is itself set by reflection and field-line squashing, geometry can control whether and where this so-called `helicity barrier' forms, as well as the compressive-to-Alfvénic mode ratio, both of which strongly affect solar wind thermodynamics.
As \cite{Squire_2026} emphasize, determining the resulting species and directional heating partitions requires a kinetic description of these interactions, and thus a kinetic model valid in arbitrary geometry.

Gyrokinetic theory supplies the low-frequency part of this problem.
The core idea is to follow guiding-center dynamics, rather than that of individual particles, averaging over their rapid cyclotron motion while retaining finite-Larmor-radius effects, Landau damping, nonlinear electromagnetic drifts, parallel streaming, and phase mixing \citep{Catto_1978, Antonsen_1980, Frieman_1982, Hahm_1988_PoF, Brizard_2007, Howes_2006, Schekochihin_2008, Barnes_2010a, Krommes_2012, Kawazura_2019, Kawazura_2020, Howes_2024}.
This approach has been widely used in magnetic-confinement fusion, where it has become a central tool for predicting turbulent transport and assessing confinement and burning-plasma performance \citep[see, e.g.,][]{Garbet_2010, Howard_2025}.
These studies retain the inhomogeneous fields associated with toroidal geometry but still rely on useful device-imposed symmetries which simplify the problem \citep{Gorler_2011, Abel_2013, Maurer_2020}.
Many astrophysical applications of gyrokinetics adopt a slab geometry (assuming a straight, uniform magnetic field) often with a homogeneous equilibrium \citep{Howes_2006, Numata_2010}.
Even though solar-wind expansion can modify turbulent anisotropy and energy partition at one astronomical unit \citep{Dong_2014}, these assumptions are reasonable on scales over which the equilibrium varies little.
However, closer to the Sun, equilibrium gradients become harder to neglect, particularly below and around the Alfvén surface \citep{Kasper_2021, Chhiber_2022}.
Given the coexistence of open magnetic flux, closed coronal loops, and streamer structures \citep{Abbo_2016, Cranmer_2019}, we consider a gyrokinetic framework that remains agnostic about the general magnetic geometry crucial to investigating the influence of such structures.

For these reasons, we derive a system of gyrokinetic equations for an arbitrary geometry.
We assume that the turbulent fluctuations vary much more rapidly across the magnetic field than the equilibrium does, while allowing their correlation length along the field to be comparable to the scale on which the equilibrium varies.
Because this work is not a gyrokinetic transport theory, we assume the background is prescribed from observations or numerical experiments.
Nonetheless, it must satisfy the kinetic equilibrium balances required to sustain it, which we enforce with an effective source that acts as a closure for the background (its physical origin lies outside gyrokinetic physics).
This choice allows the background to be specified from observations or a global model while leaving its transport-timescale evolution outside the present calculation.

The remainder of the paper is as follows.
Sections~\ref{sec:GoverningEquations}--\ref{sec:GyrokineticOrdering} introduce the governing equations, geometry, and ordering.
Section~\ref{sec:GyrokineticToolbox} reviews the averaging and coordinate identities, which readers familiar with gyrokinetics may consult as needed.
Sections~\ref{sec:0thOrder}--\ref{sec:2ndOrder} develop the perturbative expansion and field equations.
Section~\ref{sec:Limits} recovers the homogeneous slab and rotating tokamak limits as checks on the general equations.
For a straight expanding flux tube, it derives an FLR-MHD model and shows how it reduces to inhomogeneous reduced MHD at long wavelengths.
Finally, section~\ref{sec:Discussion} discusses applications of this model.

%=============================
\section{Governing equations}
\label{sec:GoverningEquations}
%=============================

Throughout this work, we describe the plasma using the non-relativistic Maxwell--Boltzmann system under a prescribed gravitational acceleration, expressing the equations in Gaussian units.

%------------------------------
\subsection{Kinetic equation}
\label{subsec2:KineticEquation}
%------------------------------

For each species $s$ composing the plasma, $f_s ( \boldsymbol{r}, \boldsymbol{v}, t )$ denotes the distribution function in phase-space, where $\boldsymbol{r}$, $\boldsymbol{v}$ and $t$ denote particle position, velocity and time, respectively \citep[see, e.g.,][]{Nicholson_1983, Ichimaru_1973, Hazeltine_1992, Kulsrud_2005}.
The governing equation of the distribution function is given by the Boltzmann equation \citep{Boltzmann_1872},
\begin{equation}
\label{eq:Boltzmann-OG}
    \pd{f_s}{t} + \boldsymbol{v} \cdot \bnabla f_s + \boldsymbol{a}_s \cdot \pd{f_s}{\boldsymbol{v}}
    =
    \mathcal{C} \left[ f_s \right] + \mathcal{S}_s,
\end{equation}
where $\mathcal{C} \left[ f_s \right]$ is the Landau collision operator \citep{Landau_1936}, while the source $\mathcal{S}_s$ represents external transport physics required to maintain the prescribed equilibrium; its role will be made precise once the turbulent average has been introduced in \S\ref{subsec:small-scale-avg}.
The total acceleration is made up of terms due to both the Lorentz force and the external gravitational field:
\begin{equation}
    \boldsymbol{a}_s \left( \boldsymbol{r}, \boldsymbol{v}, t \right) \doteq \frac{q_s}{m_s} \left[ \boldsymbol{E} \left( \boldsymbol{r}, t \right) + \frac{\boldsymbol{v}}{c} \times \boldsymbol{B} \left( \boldsymbol{r}, t \right) \right] + \boldsymbol{g} \left( \boldsymbol{r} \right), 
\end{equation}
where $q_s$ and $m_s$ are the charge and mass of species $s$, $c$ is the speed of light, and $\boldsymbol{g}$ is the gravitational acceleration.
To isolate the dynamics of turbulent fluctuations, we split both the electromagnetic fields and the distribution function into two components: an equilibrium piece and a turbulent (fluctuating) one, respectively:
\begin{align}
\label{eq:decomposition}
    f_s &= F_s + \delta f_s,
    &
    \boldsymbol{E} &= \boldsymbol{E}_0 + \delta \boldsymbol{E},
    &
    \boldsymbol{B} &= \boldsymbol{B}_0 + \delta \boldsymbol{B}.
\end{align}
We specify the method of splitting these equilibrium and fluctuating quantities later in \S\ref{subsec:small-scale-avg}.

%----------------------------------------------
\subsection{Flow-relative velocity coordinates}
\label{subsec2:BulkFlow}
%----------------------------------------------

To isolate the effect of an outflow on the turbulent dynamics, we write
\begin{equation}
    \boldsymbol{v} = \boldsymbol{u}_{0s} \left( \boldsymbol{r}, t \right) + \boldsymbol{w},
\end{equation}
where $\boldsymbol{u}_{0s}$ is the large-scale outflow of species $s$, defined at leading order in \S\ref{subsec2:EquilibriumForces}, while $\boldsymbol{w}$ is the corresponding thermal velocity.
In the frame following the outflow of species $s$, the Boltzmann equation becomes
\footnote{
    The shift has unit Jacobian, $\dd^3 \boldsymbol{v} = \dd^3 \boldsymbol{w}$, so the density is unchanged.
    The first velocity moment becomes $\int \dd^3 \boldsymbol{v} \, \boldsymbol{v} \, f_s = \int \dd^3 \boldsymbol{w} \, (\boldsymbol{u}_{0s} + \boldsymbol{w}) f_s$.
    Since $\boldsymbol{u}_{0s}$ is only the leading-order flow (\S\ref{subsec2:EquilibriumForces}), the equilibrium can still carry a small mean velocity relative to it, $\int \dd^3 \boldsymbol{w} \, \boldsymbol{w} \, F_s = n_s (\boldsymbol{u}_s - \boldsymbol{u}_{0s})$, where $n_s$ and $\boldsymbol{u}_s$ are the density and mean velocity of $F_s$.
    This difference is first order, and is carried by the first-order correction to the equilibrium distribution (\S\ref{subsec:multiscale}).
    }
\begin{equation}
\label{eq:Boltzmann}
    \pD{f_s} + \boldsymbol{w} \cdot \bnabla f_s + \left( \boldsymbol{a}_s - \pD{\boldsymbol{u}_{0s}} - \boldsymbol{w} \cdot \bnabla \boldsymbol{u}_{0s} \right) \cdot \pd{f_s}{\boldsymbol{w}}
    =
    \mathcal{C} \left[ f_s \right] + \mathcal{S}_s,
\end{equation}
where we have introduced the material derivative
\begin{equation}
    \pD{} \doteq \left.\pd{}{t}\right|_{\boldsymbol{r},\boldsymbol{w}}
    +\boldsymbol{u}_{0s} \cdot \left. \pd{}{\boldsymbol{r}} \right|_{t,\boldsymbol{w}}.
\end{equation}
The final two terms in parenthesis are the inertial accelerations generated by the temporal and spatial variation of the moving velocity coordinate.
Thus, measuring velocity relative to the prescribed flow conveniently retains the coupling between thermal particle motion and the large-scale outflow \citep{Brizard_1995, Sugama_1998_PoP}.

%--------------------------------------------------------
\subsection{Collisions, sources and effective collisions}
\label{subsec2:EffectiveCollisions}
%--------------------------------------------------------

The collision operator on the right-hand side of \eqref{eq:Boltzmann} describes irreversible relaxation while conserving the total particle energy summed over species.
In the context of kinetic plasma, phase mixing and nonlinear interactions generate fine velocity-space structures that only collisions regularize \citep{Sugama_1996_PoP, Abel_2008, Watanabe_2004, Schekochihin_2008, Tatsuno_2009_PRL}.
For out-of-equilibrium distribution functions, the Boltzmann $H$ theorem guarantees that collisions never decrease the total entropy \citep{Boltzmann_1872, Landau_1936, Krommes_1994, Abel_2008, Adkins_2018, Nastac_2024}.
The source term on the right-hand side of \eqref{eq:Boltzmann} represents all the velocity moments of the distribution functions required to sustain the prescribed equilibrium but are not described here.
In other words, it models the unresolved particle, momentum, and energy exchanges, including processes outside the adopted gyrokinetic ordering.
Thus, $\mathcal S_s$ should not be interpreted as a local injection mechanism, but as an effective closure for the physics required to sustain the prescribed background.
Although the source can formally sustain any equilibrium, $F_{0s}$ must not be able to drive instabilities that grow faster than the gyrokinetic ordering allows, since such instabilities lie outside the present framework.
We group these two terms together, introducing an effective collision operator
\begin{equation}
\label{eq:EffectiveColl}
    \mathcal{C}^{\rm eff} \left[ f_s \right] \doteq \mathcal{C} \left[ f_s \right] + \mathcal{S}_s,
\end{equation}
which encapsulates both the collisional physics and the external support needed to sustain the equilibrium dynamics.

%--------------------------------------------
\subsection{Maxwell equations and potentials}
\label{subsec2:MaxwellEquations}
%--------------------------------------------

The Boltzmann equation \eqref{eq:Boltzmann-OG} is closed by the non-relativistic Maxwell equations \citep{Maxwell_1865}:
\begin{subequations}
\label{eq:Maxwell}
\begin{align}
\label{eq:Maxwell-Gauss}
    \Div{\boldsymbol{E}} &= 4 \pi \varrho_c, \\
\label{eq:Maxwell-DivB}
    \Div{\boldsymbol{B}} &= 0, \\
\label{eq:Maxwell-Faraday}
    \Curl{\boldsymbol{E}} &= - \frac{1}{c} \pd{\boldsymbol{B}}{t}, \\
\label{eq:Maxwell-Ampere}
    \Curl{\boldsymbol{B}} &= \frac{4 \pi}{c} \boldsymbol{J},
\end{align}
\end{subequations}
where the charge density and the electric current density are defined as
\begin{align}
    \varrho_c & \doteq \sum_s q_s \intw \, f_s,
    &
    \boldsymbol{J} & \doteq \sum_s q_s \intw \, \left( \boldsymbol{u}_{0s} + \boldsymbol{w} \right) f_s.
\end{align}
A direct consequence of \eqref{eq:Maxwell-Ampere} in the low-frequency approximation used here is that the current is divergence-free, $\Div{\boldsymbol{J}} = 0$.
Using this result in the continuity equation
\begin{equation}
    \pd{\varrho_c}{t} + \Div{\boldsymbol J} = \sum_s q_s \intw \mathcal S_s
\end{equation}
gives $\partial \varrho_c / \partial t = 0$ in the absence of sources, so an initially quasineutral state remains quasineutral.
To preserve quasineutrality in the presence of sources, we require
\begin{equation}
    \sum_s q_s \intw \mathcal S_s = 0.
\end{equation}
We thus still allow for nonzero particle sources for individual species.

Ampère's law also constrains the current carried by the distribution functions.
Its time derivative, combined with \eqref{eq:Maxwell-Faraday}, gives
\begin{equation}
    \pd{\boldsymbol J}{t}
    =-\frac{c^2}{4\pi}\bnabla\times\left(\bnabla\times\boldsymbol E\right).
\end{equation}
For example, a source can inject equal numbers of protons and electrons at different mean velocities, driving a current without adding net charge.

Finally, the fluctuating part of the electromagnetic fields is expressed in terms of potentials as
\begin{align}
    \delta \boldsymbol{E} = - \bnabla \delta \phi - \frac{1}{c} \pd{\delta \boldsymbol{A}}{t},
    \quad
    \delta \boldsymbol{B} = \Curl{\delta \boldsymbol{A}}.
\end{align}
We adopt the Coulomb gauge, $\Div{\delta \boldsymbol{A}} = 0$.
Following the Helmholtz decomposition \citep{Helmholtz_1858}, $\delta \phi$ carries the longitudinal electric field, while $\delta \boldsymbol{A}$ carries the transverse electric field and the magnetic perturbation.

%===========================
\section{Magnetic geometry}
\label{sec:MagneticGeometry}
%===========================

Let us consider a prescribed equilibrium magnetic field $\boldsymbol{B}_0 \doteq B_0 \vecb$, of magnitude $B_0$ and direction $\vecb$.
We make no a priori assumption about its geometry; this will be constrained by Maxwell's equations.

First, we define the gradient operator into parallel and perpendicular directions with respect to the magnetic field direction:
\begin{align}
\label{eq:grad-decomposition}
    \bnabla &= \vecb \left( \vecb \cdot \bnabla \right) + \bnabla_\perp, 
    &
    \bnabla_\perp &\doteq \left( \mathsfbi{I} - \vecb \vecb \right) \cdot \bnabla,
\end{align}
where $\mathsfbi{I}$ is the identity tensor.
Because the geometry is general, the magnetic field direction varies spatially.
We define both the magnetic curvature $\bkappa$, which points toward the local center of curvature, and magnetic twist $\taub$, which measures the winding of a given field line about another neighboring one, viz.
\begin{subequations}
\begin{align}
\label{eq:FieldLineCurvature}
    \bkappa &\doteq \vecb \cdot \bnabla \vecb, \\
    \taub &\doteq \vecb \cdot \left( \Curl{\vecb} \right).
\label{eq:MagneticTwist}
\end{align}
\end{subequations}
The spatial variation of the magnetic-field strength is constrained by the local expansion of the field.
By virtue of \eqref{eq:Maxwell-DivB}, we have 
\begin{equation}
\label{eq:div-b-general}
    \Div{\vecb} = - \vecb \cdot \bnabla \ln B_0,
\end{equation}
which expresses the magnetic-flux conservation: diverging/focusing field lines are necessarily accompanied by a decrease/increase of the field strength along their direction. 
Together, these aspects of the geometry, through \eqref{eq:Maxwell-Ampere}, fix the equilibrium current:
\begin{equation}
    \Curl{\vecb} = \taub \vecb + \vecb \times \bkappa.
\end{equation}
Its parallel and perpendicular projections give
\begin{align}
\label{eq:equilibrium-current}
    \frac{4\pi}{c} J_{\| 0} &= B_0 \taub,
    &
    \frac{4\pi}{c} \boldsymbol J_{\perp 0} &= \boldsymbol{B}_0 \times \left( \bkappa - \bnabla_\perp \ln B_0 \right).
\end{align}
The equilibrium current is therefore entirely defined by the flux-tube magnetic geometry: the parallel current is set by the magnetic twist, while the perpendicular one is set by the magnetic pressure and tension; taking the cross product of the perpendicular current gives perpendicular force balance:
\begin{equation}
    \frac{\boldsymbol J_{\perp 0} \times \boldsymbol{B}_0}{c} = - \bnabla_\perp \left( \frac{B_0^2}{8 \pi} \right) + \frac{B_0^2}{4 \pi} \bkappa.
\end{equation}

Finally, we define the right-handed orthonormal basis $\left( \unitvec{1}, \unitvec{2} , \vecb \right)$, satisfying $\unitvec{1} \times \unitvec{2} = \vecb $.
Given the nature of the problem, we will frequently switch between the Cartesian basis, in which the thermal velocity variable is 
\begin{equation}
    \boldsymbol{w} \doteq w_\perp \cos \vartheta \, \unitvec{1} + w_\perp \sin \vartheta \, \unitvec{2} + w_\parallel \vecb,
\end{equation}
with $\vartheta$ the gyroangle, and the cylindrical basis $\left( \unitvec{\perp}, \unitvec{\vartheta}, \vecb \right)$, in which it becomes 
\begin{equation}
    \boldsymbol{w} = w_\perp \unitvec{\perp} + w_\parallel \vecb,
\end{equation}
where $\unitvec{\perp} \doteq \cos \vartheta \, \unitvec{1} + \sin \vartheta \, \unitvec{2}$ and $\unitvec{\vartheta} \doteq \vecb \times \unitvec{\perp}$.

%=================================
\section{The gyrokinetic ordering}
\label{sec:GyrokineticOrdering}
%=================================

In a strongly magnetized plasma, the cyclotron motion of the particles is often much faster than the slower dynamics of parallel streaming, drifts, waves, and turbulence.
As in other gyrokinetic theories, we exploit this timescale separation to perform an asymptotic expansion of the Boltzmann equation in a small parameter $\epsilon$.
This section presents the fundamental gyrokinetic ordering that permits this asymptotic expansion.

%-------------------------------------------
\subsection{Small-amplitude fluctuations}
%-------------------------------------------

As mentioned in §\ref{subsec2:KineticEquation}, we split both the electromagnetic fields and the distribution function into equilibrium and fluctuating parts.
The latter are ordered as small perturbations of the equilibrium,
\begin{equation}
\label{eq:ordering-amplitudes}
    \frac{\left\vert \delta \boldsymbol{B} \right\vert}{\left\vert \boldsymbol{B} \right\vert}
    \sim
    \frac{c}{\vth{s}}
    \frac{\left\vert \delta \boldsymbol{E} \right\vert}{\left\vert \boldsymbol{B} \right\vert}
    \sim
    \frac{q_s \delta \phi}{T_s}
    \sim
    \frac{\delta f_s}{F_s}
    \sim
    \epsilon,
\end{equation}
where $\vth{s} \doteq \sqrt{2 T_s / m_s}$ denotes the characteristic thermal speed of species $s$, and $T_s$ corresponds to the characteristic energy scale of $F_s$, rather than some thermodynamic temperature.
Each ordering has a distinct purpose.
In order of appearance, the magnetic field perturbation remains small compared to the equilibrium magnetic field, so the latter can be treated as a guide field.
The second makes the fluctuating part of the $\boldsymbol{E}\times\boldsymbol{B}$ drift small compared with the thermal speed, while its equilibrium part can still be comparable to the speed of sound (i.e., sonic).
Then, the electrostatic energy associated with a perturbation must remain small compared to the thermal energy. Hence, the Boltzmann response to an electrostatic perturbation remains a small, perturbative correction to the equilibrium $F_s$.
For a sonic equilibrium flow, $\boldsymbol{u}_{0s} \cdot \delta \boldsymbol{A} / c$ can be of the same order as $\delta\phi$.
We therefore retain this term in the moving-frame potential and adopt the maximal ordering
    \begin{align}
        \frac{q_s \delta \phi_s'}{T_s} &\sim \epsilon,
        &
        \frac{q_s \delta \boldsymbol{A}}{m_s c} &\sim \epsilon \vth{s},
        &
    \delta \phi_s' &\doteq \delta \phi - \frac{\boldsymbol{u}_{0s} \cdot \delta \boldsymbol{A}}{c}.
\end{align}
To remain as general as possible, we also order the thermal and magnetic pressures to be comparable, viz., 
\begin{equation}
\label{eq:ordering-beta}
    \beta \doteq \frac{8 \pi n_s T_s}{B_0^2} \sim 1.
\end{equation}

%------------------------------
\subsection{Scale separation}
\label{subsec:scale-separation}
%------------------------------

\begin{figure}
    \centering
    \input{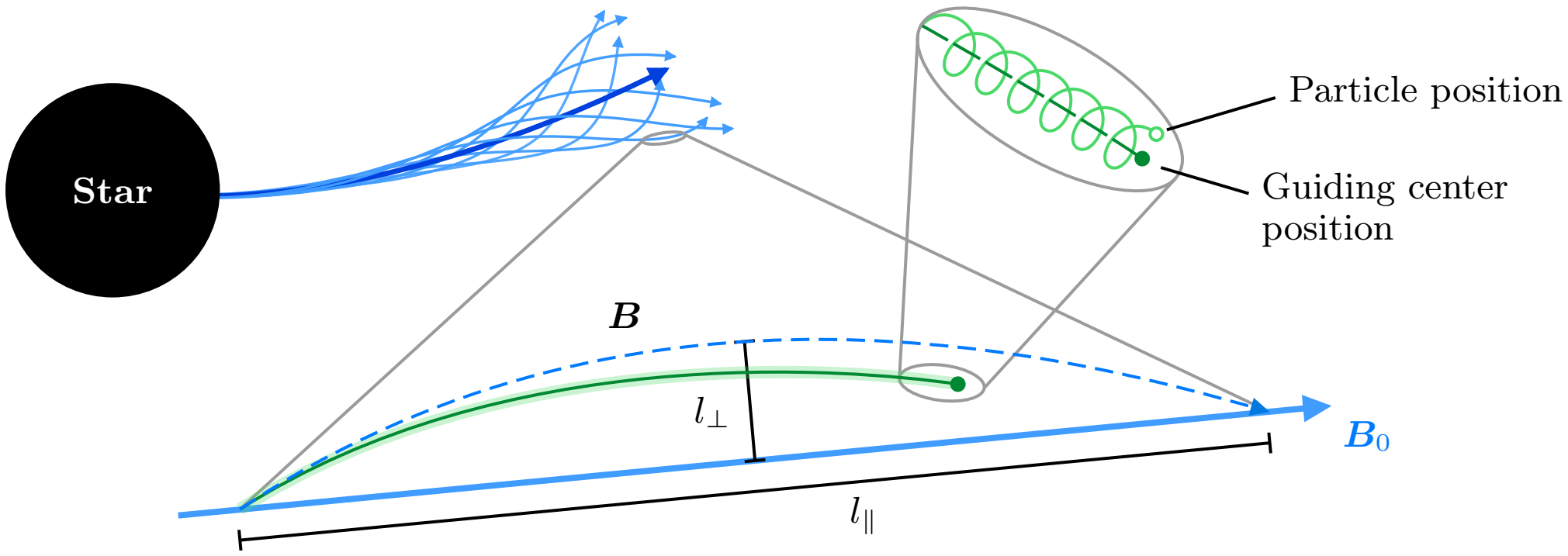}
    \caption{
        Schematic of the multiscale dynamics of a strongly magnetized astrophysical plasma.
        On macroscopic scales, we represent the plasma as a magnetic flux tube embedded in the equilibrium field $\boldsymbol{B}_0$.
        Turbulent fluctuations distort the field on smaller scales, producing the total magnetic field $\boldsymbol{B}$ and defining characteristic parallel and perpendicular correlation lengths $l_\parallel$ and $l_\perp$.
        At microscopic scales, charged particles undergo rapid gyromotion about guiding centers that evolve on slower drift and turbulent timescales.
    The particle position therefore traces a Larmor orbit about the guiding center, while the guiding-center trajectory represents the gyroangle-averaged motion retained by gyrokinetics.
        }
    \label{fig:guiding-center}
\end{figure}

A strongly magnetized plasma is intrinsically anisotropic, with fluctuations varying more rapidly across the equilibrium magnetic field than along it (see figure~\ref{fig:guiding-center}).
This anisotropy is characterized by two correlation lengths, $l_\perp$ and $l_\parallel$, in the directions perpendicular and parallel to the magnetic field, respectively, and we order
\begin{equation}
    l_\perp \sim \epsilon \, l_\parallel.
\end{equation}
To retain equilibrium variation along the field at leading order, we take $l_\parallel$ to be comparable to the equilibrium scale $L$,
\begin{equation}
    l_\parallel \sim L.
\end{equation}
Finally, to retain finite-Larmor-radius physics, we order the perpendicular turbulent scale as
\begin{align}
\label{eq:ordering-Debye}
    \lambda_{\rm D} \ll l_\perp &\sim \rho_s,
    &
    \rho_s &\doteq \frac{\vth{s}}{\left\vert \Omega_s \right\vert},
    &
    \lambda_{\rm D}^{-2} &\doteq \sum_s \frac{4 \pi n_{0s} q_s^2}{T_s}
\end{align}
where $\Omega_s \doteq q_s B_0 / ( m_s c )$ is the cyclotron frequency and $\lambda_{\rm D}$ denotes the characteristic Debye length, with $n_{0s}$ the equilibrium density of species $s$.

Farther from the Sun, the situation simplifies: the parallel correlation length of the fluctuations can be much shorter than the scale on which the mean field varies, $l_\parallel\ll L$ \citep{Perrone_2018, Cuesta_2022}.
Since our ordering ties the amplitude of the fluctuations to their anisotropy, $|\delta\boldsymbol B|/B_0\sim l_\perp/l_\parallel$, the equilibrium gradients are then a small correction at all scales.
Namely, at MHD scales ($l_\perp\gg\rho_s$),
\begin{equation}
    \frac{\rho_s}{L}\ll\frac{l_\perp}{L}\sim\frac{l_\parallel}{L}\,\frac{|\delta\boldsymbol B|}{B_0}\ll\frac{|\delta\boldsymbol B|}{B_0},
\end{equation}
and at ion scales ($l_\perp\sim\rho_s$),
\begin{equation}
    \frac{\rho_s}{L}\sim\frac{l_\parallel}{L}\,\frac{|\delta\boldsymbol B|}{B_0}\ll\frac{|\delta\boldsymbol B|}{B_0}\ll1.
\end{equation}
Either way, the terms due to gradients of the equilibrium are smaller than those arising from the fluctuations by a factor of $l_\parallel/L$, and we recover the homogeneous slab (see \S\ref{subsec:homogeneous-slab}).
Closer to the Sun, $l_\parallel\sim L$, the gradients enter at leading order, and, for example, parallel variations of the Alfvén speed reflect Alfvén waves (see \S\ref{subsec:FLR-expansion}).

%-------------------------
\subsection{Timescales}
\label{subsec2:Timescales}
%-------------------------

We order the fluctuation frequency $\omega$, measured in the frame following the equilibrium flow $\boldsymbol{u}_{0s}$,
\begin{align}
    \omega &\sim \frac{\vth{s}}{l_\parallel} \sim \epsilon \absOmega{s}.
\end{align}
In this frame, the ordering applies to the material derivative $\mathrm D/\mathrm D t$ of \S\ref{subsec2:BulkFlow} as a whole.
Since $\delta f_s / F_s \sim \epsilon$, we have,
\begin{equation}
    \pD{\delta f_s}
    = \pd{\delta f_s}{t} + \boldsymbol{u}_{0s} \cdot \bnabla \delta f_s
    = \mathcal{O} \left( \epsilon^2 \absOmega{s} F_s \right).
\end{equation}
In the same frame, the fluctuating magnetic energy density $\delta B^2/(8\pi)$ evolves on the timescale $\omega^{-1}$, so
\begin{equation}
    \pD{\delta B^2}
    \sim \omega \, \epsilon^2 B_0^2 \sim \epsilon^3 \absOmega{s} B_0^2,
\end{equation}
and it sets the third-order scale of fluctuation-energy exchange.
We remind the reader that we take the background to be stationary on the fluctuating timescales of interest and a gyrokinetic transport theory describing its slow evolution is outside the scope of this work.

%--------------------------------
\subsection{Equilibrium forces}
\label{subsec2:EquilibriumForces}
%--------------------------------

The ordering of the equilibrium dynamics follows from the momentum equation obtained from \eqref{eq:Boltzmann}:
\begin{equation}
\label{eq:momentum-balance}
    \boldsymbol{u}_s \cdot \bnabla \boldsymbol{u}_s = - \frac{\bnabla \bcdot \mathsfbi{P}_s}{m_s n_{0s}} + \frac{q_s}{m_s} \left( \boldsymbol{E}_0 + \frac{\boldsymbol{u}_s}{c} \times \boldsymbol{B}_0 \right) + \boldsymbol{g} + \frac{1}{n_{0s}} \intw \boldsymbol{w} \, \mathcal{C}^{\rm eff} \left[ F_s \right].
\end{equation}
We allow the outflow to be comparable to the particle thermal motion, $\left\vert \boldsymbol{u}_s \right\vert \sim \vth{s}$.
Applying the gyrokinetic ordering to \eqref{eq:momentum-balance} then gives
\begin{equation}
    \frac{\vth{s}^2}{L} \sim \frac{q_s}{m_s} \left( \boldsymbol{E}_0 + \frac{\boldsymbol{u}_s}{c} \times \boldsymbol{B}_0 \right) \sim \boldsymbol{g} \sim \vth{s} \, \nu_{\rm coll} \sim \epsilon \absOmega{s} \vth{s},
\end{equation}
where $\nu_{\rm coll}$ represents the effective collision frequency.

The Lorentz acceleration is therefore first order.
Its perpendicular projection gives
\begin{align}
    \boldsymbol{u}_{s\perp} &= \boldsymbol{u}_E + \mathcal{O} \left( \epsilon \vth{s} \right),
    &
    \boldsymbol{u}_E &\doteq c \, \frac{\boldsymbol{E}_0 \times \boldsymbol{B}_0}{B_0^2},
\end{align}
where $\boldsymbol{u}_E$ is the equilibrium $\boldsymbol{E} \times \boldsymbol{B}$ drift, common to all species.
 Its parallel projection shows that $E_{0 \parallel}$ is first order, while $u_{\parallel s} \doteq \boldsymbol{u}_s \cdot \vecb$ remains zeroth order and species-dependent.
 We thus define the leading-order flow
\begin{equation}
\label{eq:leading-flow}
    \boldsymbol{u}_{0s}\doteq\boldsymbol{u}_E+u_{\parallel s}\vecb,
    \qquad
    \boldsymbol{u}_s-\boldsymbol{u}_{0s}=\mathcal{O}(\epsilon\vth{s}),
\end{equation}
so that the perpendicular Lorentz acceleration in \eqref{eq:momentum-balance} is $\Omega_s(\boldsymbol{u}_s-\boldsymbol{u}_{0s})\times\vecb$.
Since $\boldsymbol{w}$ is measured relative to $\boldsymbol{u}_{0s}$ (see \S\ref{subsec2:BulkFlow}), this first-order flow is carried by the first-order correction to the equilibrium distribution rather than by the frame (see \S\ref{subsec:multiscale}).
Finally, the stationary Faraday law \eqref{eq:Maxwell-Faraday} gives the following constraint: $\bnabla \times (\boldsymbol{u}_E\times\boldsymbol{B}_0)=\boldsymbol{0}$ at leading order.

%=============================
\section{Gyrokinetic toolbox}
\label{sec:GyrokineticToolbox}
%=============================

The gyrokinetic approach averages over the fast gyromotion of strongly magnetized particles and tracks their guiding center rather than their exact position.
We therefore define the guiding center position as
\begin{equation}
\label{eq:def-Rs}
    \Rs \doteq \boldsymbol{r} + \frac{ \boldsymbol{w} \times \vecb}{\Omega_s}.
\end{equation}
We now briefly recap the useful identities needed to derive the gyrokinetic equations, given that we will be working in terms of guiding-center dynamics rather than individual particle orbits.

%--------------------------------------
\subsection{Gyroaverages and integrals}
\label{subsec:gyroaverages}
%--------------------------------------

\begin{figure}
    \centering
    \input{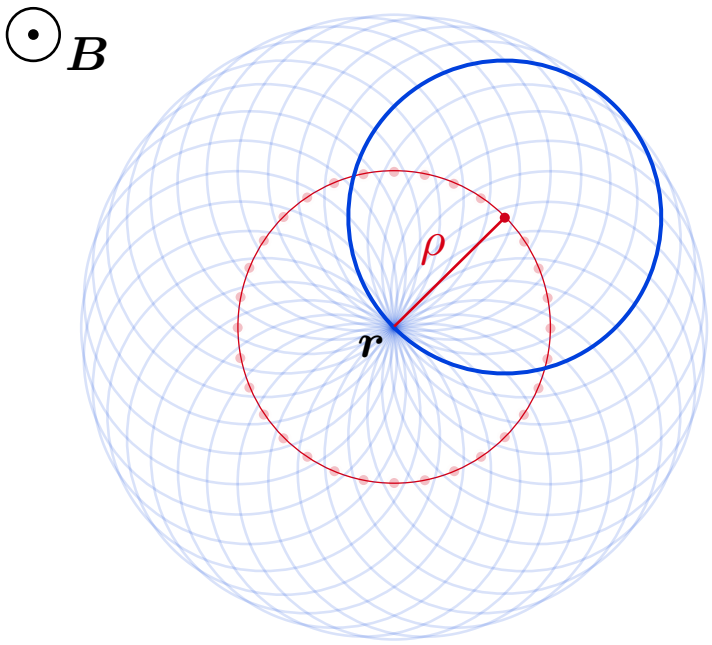}
    \caption{
        Geometrical distinction between gyroaveraging at fixed guiding-center and fixed particle position.
        For a given guiding center $\Rs$, varying the gyroangle moves the particle around a Larmor orbit of radius $\rho_s$; averaging along this orbit defines the gyroaverage at fixed $\Rs$.
        Conversely, if the particle position $\boldsymbol{r}$ is held fixed, the guiding centers of all Larmor orbits passing through $\boldsymbol{r}$ lie on a circle of radius $\rho_s$ centered on that point.
        The blue circles illustrate such orbits, while the red circle traces the corresponding guiding-center positions.
        Thus, the two gyroaverages integrate over the same gyroangle but fix different spatial coordinates.
    }
    \label{fig:gyro-avg}
\end{figure}

To eliminate the fast cyclotron motion, we require two gyroaverages.
The first, following \cite{Catto_1978} and \cite{Howes_2006}, fixes the guiding-center position $\Rs$ and averages over the particles' Larmor orbit.
The second gyroaverage fixes the particle position $\boldsymbol{r}$ and, for a given Larmor radius, averages over all guiding-center positions surrounding that particle position (see figure \ref{fig:gyro-avg}).
This is required when solving the Maxwell equations because the electromagnetic fields are emitted at the particle location, and so the charge and current densities must be evaluated there.
For a given function $g$, we define these two gyroaverages as
\begin{subequations}
\begin{align}
    \Ringavg{g} &\doteq \frac{1}{2 \pi} \int_0^{2\pi} \dd \vartheta \, g \left( \Rs, w_\parallel, w_\perp, \vartheta, t \right),
    \\
    \ringavg{g} &\doteq \frac{1}{2 \pi} \int_0^{2\pi} \dd \vartheta \, g \left( \boldsymbol{r}, w_\parallel, w_\perp, \vartheta, t \right).
\end{align}
\end{subequations}

The same distinction is needed with the velocity-space integrals.
Because the guiding center depends on both the velocity variable and the particle location $\Rs \left( \boldsymbol{r}, \boldsymbol{w} \right)$, we take the velocity integrals in the definitions of density and current at constant $\boldsymbol{r}$.
Therefore, even if not stated explicitly, we will always have
\begin{equation}
\label{eq:vel-int}
    \intw g ( \Rs, \boldsymbol{w} ) = \intw g \left( \boldsymbol{r} + \frac{ \boldsymbol{w} \times \vecb}{\Omega_s}, \boldsymbol{w} \right).
\end{equation}
In other words, the guiding-center functions are mapped back to the particle position before integrating over velocity space.

%-------------------------
\subsection{Derivatives}
\label{subsec:derivatives}
%-------------------------

To avoid ambiguity, we reserve the notation $\bnabla$ for gradients with respect to the particle position $\boldsymbol{r}$, instead writing derivatives with respect to the guiding-center position explicitly as $\partial / \partial \Rs$.
Using the definition of $\Rs$, the chain rule at fixed velocity gives
\begin{equation}
\label{eq:guiding-center-chain-rule}
    \bnabla
    =
    \left( \bnabla \Rs \right) \cdot \pd{}{\Rs}
    =
    \left( \mathsfbi{I} + \boldsymbol{w} \times \bnabla \frac{\vecb}{\Omega_s} \right) \cdot \pd{}{\Rs}
    =
    \pd{}{\Rs} + \mathcal{O} \left( \epsilon \right).
\end{equation}
Particle-position and guiding-center gradients are thus identical to leading order.

A second useful identity concerns derivatives with respect to the gyroangle.
Because turbulent fluctuations can vary on the Larmor scale, there is a discrepancy between the gyroangle derivative taken at fixed particle position and fixed guiding-center:
\begin{equation}
    \left. \pd{}{\vartheta} \right|_{\boldsymbol{r}, w_\parallel, w_\perp}
    = \left. \pd{}{\vartheta} \right|_{\Rs, w_\parallel, w_\perp} + \frac{1}{\Omega_s} \left( \pd{\boldsymbol{w}}{\vartheta} \times \vecb \right) \cdot \pd{}{\Rs} + \mathcal{O} \left( \epsilon \right).
\end{equation}
Using $\partial \boldsymbol{w} / \partial \vartheta \times \vecb = \boldsymbol{w}_\perp$, together with \eqref{eq:guiding-center-chain-rule}, we obtain
\begin{equation}
\label{eq:gyroangle-chain-rule}
    \left. \pd{}{\vartheta} \right|_{\boldsymbol{r}, w_\parallel, w_\perp}
    =
    \left. \pd{}{\vartheta} \right|_{\Rs, w_\parallel, w_\perp} + \frac{\boldsymbol{w}_\perp}{\Omega_s} \cdot \bnabla_\perp  + \mathcal{O} \left( \epsilon \right).
\end{equation}
As a consequence, a quantity like an electromagnetic field perturbation that is gyroangle-independent at fixed particle position acquires a gyroangle dependence when expressed at fixed guiding center.

%---------------------------------
\subsection{Small-scale averaging}
\label{subsec:small-scale-avg}
%---------------------------------

As anticipated in \S\ref{sec:GoverningEquations}, we now define the separation between equilibrium and fluctuating quantities using a formal asymptotic Reynolds average \citep{Reynolds_1895}.
The Reynolds average is composed of two successive averages.
The first is over a perpendicular plane of size $l_{\rm avg}$.
We demand 
\begin{equation}
    l_\perp \ll l_{\rm avg} \ll L,
\end{equation}
so all turbulent perturbations in a given perpendicular plane average out while preserving the large-scale structure of the equilibrium.
The second average is over time.
Taking advantage of the timescale separation between turbulent fluctuations and the slow background evolution, we introduce the time average over a window $T$ with
\begin{equation}
    \omega^{-1} \ll T,
\end{equation}
so all turbulent dynamics are eliminated under the time average.
\footnote{
    In our specific case of a prescribed background, we have assumed it to be stationary, but it formally evolves on a timescale $\tau \sim 1/ ( \epsilon^3 \absOmega{s} )$, so the time average described here is valid given a gyrokinetic transport theory within this general framework. 
}
The turbulent average is therefore the combination of these two averages, viz.,
\begin{equation}
    \turbavg{\dots} \doteq \left\langle \left\langle \dots \right\rangle_\perp \right\rangle_T.
\end{equation}
For a given quantity $Q$, applying the turbulent average therefore splits it into two components, an equilibrium $Q_0 \doteq \turbavg{Q}$ and a fluctuating part $\delta Q = Q - \turbavg{Q}$.
Up to corrections of order $l_{\rm avg}/L$, the turbulent average commutes with spatial derivatives of equilibrium quantities.
As an example, if one considers the term $g \nabla Q_0$, with $g$ an arbitrary quantity, the turbulent average of this term gives
\begin{equation}
    \turbavg{g \nabla Q_0} = \turbavg{g} \, \nabla Q_0. 
\end{equation}

%--------------------------------
\subsection{Multiscale expansion}
\label{subsec:multiscale}
%--------------------------------

We now translate the gyrokinetic ordering into an explicit asymptotic expansion of the Maxwell--Boltzmann system.
We expand the distribution function, the fields and the accelerations as
\begin{subequations} 
\label{eq:expansions}
\begin{align}
    f_s &= F_{0s} + F_{1s} + F_{2s} + \delta f_{1s} + \delta f_{2s}, \\
    \boldsymbol{E} &= \boldsymbol{E}_0 + \delta \boldsymbol{E}_1 + \delta \boldsymbol{E}_2, \\
    \boldsymbol{B} &= \boldsymbol{B}_0 + \delta \boldsymbol{B}_1 + \delta \boldsymbol{B}_2, \\
    \boldsymbol{a}_s &= \boldsymbol{a}_{0s} + \boldsymbol{a}_{1s} + \delta \boldsymbol{a}_{1s} + \delta \boldsymbol{a}_{2s},
\end{align}
\end{subequations}
where the index number denotes the order in $\epsilon$. Note that we leave the potentials unexpanded and write their first-order terms $\delta\phi_1$ and $\delta\boldsymbol A_1$ simply as $\delta\phi$ and $\delta\boldsymbol A$. At second order, the force from $\delta\phi_2$ and $\delta\boldsymbol A_2$ acting on $F_{0s}$ gives a total gyroangle derivative, whose average at fixed $\Rs$ vanishes, and we will therefore only ever have to determine the fields to first order.

%===================================================
\section{Zeroth order of the perturbative expansion}
\label{sec:0thOrder}
%===================================================

At leading order, the Boltzmann equation \eqref{eq:Boltzmann} involves only the leading-order equilibrium distribution:
\begin{equation}
\label{eq:Boltzmann0}
    \Omega_s \left( \boldsymbol{w} \times \vecb \right) \cdot \pd{F_{0s}}{\boldsymbol{w}} = - \Omega_s \pd{F_{0s}}{\vartheta} = 0.
\end{equation}
Since $\Omega_s$ is everywhere non-zero, the leading-order equilibrium is independent of gyroangle:
\begin{equation}
\label{eq:gyrotropy}
    F_{0s} = F_{0s} \left(\boldsymbol{r}, w_\parallel, w_\perp \right).
\end{equation}
Gyrotropy is thus not assumed a priori, but emerges as the leading-order consequence of the rapid cyclotron motion.

%==================================================
\section{First order of the perturbative expansion}
\label{sec:1stOrder}
%==================================================

The following balance gives the first order correction:
\begin{equation}
\label{eq:Boltzmann1}
\begin{split}
    &\left( \boldsymbol{u}_{0s} + \boldsymbol{w} \right) \cdot \bnabla F_{0s}
    + \boldsymbol{w}_\perp\cdot\bnabla\delta f_{1s}
    + \delta \boldsymbol{a}_{1s} \cdot\pd{F_{0s}}{\boldsymbol{w}} 
    + \left[ \boldsymbol{a}_{1s} - \left(\boldsymbol{u}_{0s} + \boldsymbol{w} \right) \cdot \bnabla \boldsymbol{u}_{0s} \right] \cdot \pd{F_{0s}}{\boldsymbol{w}} \\
    &- \Omega_s \pd{F_{1s}}{\vartheta} - \Omega_s \left. \pd{\delta f_{1s}}{\vartheta} \right|_{ \boldsymbol{r}, w_\parallel, w_\perp}
    = \mathcal{C}^{\rm eff} \left[ F_{0s} \right],
\end{split}
\end{equation}
where the equilibrium and fluctuating accelerations at first order are
\begin{align}
    \label{eq:first-equilibrium-acceleration}
    \boldsymbol{a}_{1s} &= \frac{q_s}{m_s} E_{0\parallel} \vecb + \boldsymbol{g}, \\
    \label{eq:first-fluct-acceleration}
    \delta\boldsymbol{a}_{1s} &= \frac{q_s}{m_s} \left[ - \bnabla_\perp \delta \phi_s'
    + \frac{\boldsymbol{w}}{c} \times \left( \bnabla_\perp \times \delta \boldsymbol{A} \right) \right].
\end{align}
Both the equilibrium Lorentz force and its first-order perturbation appear at the same order because they act on different spatial scales.
As demonstrated in §\ref{subsec2:EquilibriumForces}, the equilibrium accelerations act on larger scales $\vth{s}^2 / L \sim \epsilon \absOmega{s} \vth{s}$. In contrast, the first-order fluctuations act on small scales, but their small amplitudes make them scale as $ \epsilon \vth{s}^2 / \rho_s \sim \epsilon \absOmega{s} \vth{s} $.
Therefore, both appear at the same order.

The first-order balance \eqref{eq:Boltzmann1} includes both equilibrium and fluctuations.
We therefore first solve the equilibrium balance, then inject the result into the fluctuation remainder to solve this balance.

%---------------------------------
\subsection{Equilibrium balance}
\label{subsec:1stOrderEquilibrium}
%---------------------------------

Averaging \eqref{eq:Boltzmann1} over turbulent fluctuations leaves the equilibrium balance
\begin{equation}
\label{eq:Boltzmann1-eq}
    \mathcal{C}^{\rm eff}[F_{0s}] = \left( \boldsymbol{u}_{0s} + \boldsymbol{w} \right) \cdot \bnabla F_{0s}
    - \Omega_s\pd{F_{1s}}{\vartheta} + \left[\boldsymbol{a}_{1s}
    - \left(\boldsymbol{u}_{0s} + \boldsymbol{w} \right) \cdot\bnabla \boldsymbol{u}_{0s}  \right]\cdot\pd{F_{0s}}{\boldsymbol{w}},
\end{equation}
that fixes what $\mathcal{C}^{\rm eff} \left[ F_{0s} \right]$ must be to self-consistently sustain the prescribed equilibrium.
This kinetic balance carries far more information than any set of fluid balances because it provides a pointwise constraint in the full phase-space. 
To illustrate this, we define the leading-order density, pressure tensor, internal-energy density, and the flux of the latter as, respectively,
\begin{align}
\label{eq:equilibrium-moments}
    n_{0s} & \doteq \int \dd^3 \boldsymbol{w} \, F_{0s},
    & \mathsfbi{P}_{0s} & \doteq m_s \int \dd^3 \boldsymbol{w} \, \boldsymbol{w} \boldsymbol{w} \, F_{0s}, \\ \nonumber
    \mathcal{U}_{0s} & \doteq m_s \int \dd^3 \boldsymbol{w} \, \frac{w^2}{2} F_{0s},
    & \boldsymbol{q}_{0s} & \doteq m_s \int \dd^3 \boldsymbol{w} \, \boldsymbol{w} \, \frac{w^2}{2} F_{0s}.
\end{align}
We then take the first three velocity moments of \eqref{eq:Boltzmann1-eq}.
In the first moment, integrating the gyroangle derivative by parts gives $\Omega_s\vecb\times\intw\boldsymbol{w}\,F_{1s}=\Omega_s n_{0s}\vecb\times(\boldsymbol{u}_s-\boldsymbol{u}_{0s})$, the perpendicular Lorentz acceleration of the first-order flow carried by $F_{1s}$ (see \S\ref{subsec2:BulkFlow}).
Through first order, we thus obtain the particle balance
\begin{equation}
\label{eq:particleBalance}
    \bnabla \cdot \left( n_{0s} \boldsymbol{u}_{0s} \right) = \intw \mathcal{C}^{\rm eff}[F_{0s}],
\end{equation}
the momentum balance
\begin{equation}
\label{eq:momentumBalance}
     \boldsymbol{u}_{0s} \cdot \bnabla \boldsymbol{u}_{0s} 
    = -\frac{\bnabla \bcdot \mathsfbi{P}_{0s}}{m_s n_{0s}}
    +\frac{q_s}{m_s}E_{0\parallel}\vecb+\Omega_s \left( \boldsymbol{u}_s - \boldsymbol{u}_{0s} \right) \times \vecb + \boldsymbol{g} 
    +\frac{1}{n_{0s}}\intw\boldsymbol{w}\,\mathcal{C}^{\rm eff}[F_{0s}],
\end{equation}
and the second velocity moment yields the energy balance
\begin{equation}
\label{eq:energyBalance}
    \bnabla \cdot \left( \mathcal{U}_{0s} \boldsymbol{u}_{0s} + \boldsymbol{q}_{0s} \right)
    +\mathsfbi{P}_{0s}:\bnabla \boldsymbol{u}_{0s}
    =\frac{m_s}{2}\intw w^2\,\mathcal{C}^{\rm eff}[F_{0s}].
\end{equation}
The particle balance \eqref{eq:particleBalance} can be used for mass loading or loss, to track the evolution of a plasma parcel along or across a flux tube with its density and flow prescribed from observations or from a global model.
The momentum balance \eqref{eq:momentumBalance} can be used to study how turbulent fluctuations evolve on top of an accelerating wind in the presence of both the Lorentz force and gravity. Gravity also implies an ambipolar electric field that might affect the turbulent dynamics. These three aspects are closely related and are known to play a significant role in the solar wind acceleration, especially close to the Sun \citep{Halekas_2023}.
The energy balance \eqref{eq:energyBalance} can be used to study the energy transport and dissipation in the plasma. The energy balance separates the reversible exchange between outflow and internal energy carried by the pressure--strain interaction from the residual heating or cooling on its right-hand side.

%----------------------------------
\subsection{Turbulent fluctuations}
\label{subsec:1stOrderFluctuations}
%----------------------------------

Now that the equilibrium part is known, we subtract it from \eqref{eq:Boltzmann1}, leaving the fluctuating part
\begin{equation}
\label{eq:Boltzmann1-fluct}
    \delta \boldsymbol{a}_{1s} \cdot \pd{F_{0s}}{\boldsymbol{w}}
    +
    \boldsymbol{w}_\perp \cdot \bnabla \delta f_{1s}
    -
    \Omega_s \left. \pd{\delta f_{1s}}{\vartheta} \right|_{ \boldsymbol{r}, w_\parallel, w_\perp} = 0.
\end{equation}

To solve this equation while remaining agnostic about the precise form of $F_{0s}$, we introduce the effective parallel and perpendicular temperatures, along with the corresponding anisotropy parameter
\begin{align}
\label{def:Effective-Temperatures}
    & \frac{1}{\TperpEff} \doteq - \frac{2}{m_s} \pd{\ln F_{0s}}{w_\perp^2},
    & \frac{w_\parallel}{\TparaEff} & \doteq - \frac{1}{m_s} \pd{\ln F_{0s}}{w_\parallel},
    & \DeltaEff & \doteq \frac{\TperpEff}{\TparaEff} - 1.
\end{align}
For a non-Maxwellian equilibrium, these quantities are not the thermodynamic temperatures; rather, they are local measures of the logarithmic slopes of $F_{0s}$ in velocity space.\footnote{
    The definition of the parallel effective temperature is understood through the combination $w_\parallel / \TparaEff$, which remains well defined at $w_\parallel = 0$ for a smooth, positive $F_{0s}$.
    A finite, nonzero $\TparaEff$ at that point requires $(1/w_\parallel)(\partial\ln F_{0s}/\partial w_\parallel)$ to approach a finite, nonzero limit as $w_\parallel\to0$.
}
With these definitions,
\begin{equation}
\label{eq:F0-velocity-gradient-general}
    \pd{F_{0s}}{\boldsymbol{w}}  = - m_s F_{0s} \left( \frac{w_\parallel}{\TparaEff} \vecb + \frac{\boldsymbol{w}_\perp}{\TperpEff} \right) = - \frac{m_s F_{0s}}{\TperpEff} \left( \boldsymbol{w} + \DeltaEff w_\parallel \vecb \right).
\end{equation}
Using the potentials of \S\ref{subsec2:MaxwellEquations} for the first-order fields and \eqref{eq:F0-velocity-gradient-general} for the velocity gradient, we write \eqref{eq:Boltzmann1-fluct} as
\begin{equation}
    \Omega_s \left. \pd{\delta f_{1s}}{\vartheta} \right|_{\boldsymbol{r}, w_\parallel, w_\perp}
    - \boldsymbol{w}_\perp \cdot \bnabla_\perp \delta f_{1s}
    =
    \frac{q_s F_{0s}}{\TperpEff} \left( \boldsymbol{w}_\perp \cdot \bnabla_\perp \delta \phi_s' + \DeltaEff \frac{w_\parallel}{c} \boldsymbol{w}_\perp \cdot \bnabla_\perp \delta A_\parallel \right).
\end{equation}
Applying the chain rule \eqref{eq:gyroangle-chain-rule}, we can recast all fluctuating quantities inside a gyroangle derivative:
\begin{equation}
\label{eq:Boltzmann1-nice}
    \left. \pd{\delta f_{1s}}{\vartheta} \right|_{\Rs, w_\parallel, w_\perp}
    =
    -
    \frac{q_s F_{0s}}{\TperpEff} \left( \left. \pd{\delta \phi_s'}{\vartheta} \right|_{\Rs, w_\parallel, w_\perp}
    +
    \DeltaEff \frac{w_\parallel}{c} \left. \pd{\delta A_\parallel}{\vartheta} \right|_{\Rs, w_\parallel, w_\perp}
    \right).
\end{equation}
The solution consists of a homogeneous $h_s$ and a particular $\delta f_{1s}^{\rm p}$ contribution, $\delta f_{1s} = h_s + \delta f_{1s}^{\rm p}$.
The homogeneous solution satisfies
\begin{equation}
    \left. \pd{h_s}{\vartheta} \right|_{\Rs, w_\parallel, w_\perp} = 0,
\end{equation}
so that $h_s = h_s \left( \Rs, w_\parallel, w_\perp, t \right)$ is gyroangle independent at fixed guiding center.
Integrating \eqref{eq:Boltzmann1-nice} then gives the particular solution
\begin{equation}
\label{eq:particular-response}
    \delta f_{1s}^{\rm p} 
    = - \frac{q_s F_{0s}}{\TperpEff} \left( \delta \phi_s' + \DeltaEff \frac{w_\parallel \delta A_\parallel}{c} \right)
    = \delta f_{1s}^{\rm Boltz} + \frac{q_s \delta \boldsymbol{A}}{m_s c} \cdot \pd{F_{0s}}{\boldsymbol{w}},
\end{equation}
where we have introduced the electromagnetic Boltzmann response for pressure anisotropic plasmas
\begin{equation}
    \delta f_{1s}^{\rm Boltz} \doteq - \frac{q_s \chi_s}{\TperpEff} F_{0s},
\end{equation}
with $\chi_s \doteq \delta \phi_s' - \boldsymbol{w} \cdot \delta \boldsymbol{A} / c$ the gyrokinetic potential.
This distinction between the Boltzmann response and the particular one will become useful in deriving the gyrokinetic equation at the next order.

The gyroangle-independent distribution function $h_s$ contains the non-adiabatic kinetic response and remains undetermined at this order.
The particular solution $\delta f_{1s}^{\rm p}$ is the instantaneous electromagnetic response of the prescribed equilibrium, generalizing the adiabatic Boltzmann response to an arbitrary gyrotropic distribution \citep{Kunz_2018}.
In the first expression in \eqref{eq:particular-response}, the electrostatic piece is the usual shielding response, while the piece proportional to $\delta A_\parallel$ exists only for an anisotropic equilibrium $\DeltaEff \ne 0$.
Interestingly, its role in the Maxwell equations follows from its parity in $w_\parallel$: if \mbox{$F_{0s}(-w_\parallel)=F_{0s}(w_\parallel)$}, then this anisotropic correction term is odd, has no density moment, and contributes only to the parallel current.
If $F_{0s}$ is skewed in $w_\parallel$, this correction can acquire an even part, and the same response can also perturb the density.
Finally, for strongly non-monotonic or multimodal equilibria, the effective temperatures require additional care, given that they can change sign at interior extrema of $F_{0s}$.
The usual electrostatic shielding can instead seed fast electrostatic instabilities, such as two-stream or bump-on-tail modes \citep{Bohm_1949, Penrose_1960}, that require physics beyond the gyrokinetic ordering adopted here.

%====================================
\section{Gyrokinetic field equations}
\label{sec:FieldEquations}
%====================================

The electromagnetic field perturbations in the gyrokinetic equation are first order. 
Therefore, we expand the corresponding Maxwell equations to the same order, yielding the full gyrokinetic Maxwell–Boltzmann system.

%------------------------------
\subsection{Quasineutrality}
\label{subsec2:Quasineutrality}
%------------------------------

In the nonrelativistic regime we are considering in this work, the Debye length is asymptotically smaller than the perpendicular fluctuation scale \eqref{eq:ordering-Debye}, and therefore, Gauss' law reduces to quasineutrality to first order in $\epsilon$,
\begin{align}
\label{eq:GK-quasineutrality}
    \sum_s q_s \delta n_s &= 0,
    &
    \delta n_s \doteq \intw \ringavg{\delta f_{1s}}.
\end{align}
The non-adiabatic response $h_s$ must therefore be compensated by the instantaneous Boltzmann response.
For the arbitrary equilibrium considered here, the response \eqref{eq:particular-response} depends on both $\delta \phi_s'$ and $\delta A_\parallel$, so quasineutrality serves as a coupled electromagnetic constraint rather than an equation for the electrostatic potential alone.

%------------------------
\subsection{Ampère's law}
%------------------------

At leading order in the turbulent dynamics, the fluctuating part of Ampère's law is
\begin{align}
\label{eq:GK-Ampere-Law}
    \bnabla_\perp \times \delta \boldsymbol B &= \frac{4 \pi}{c} \delta \boldsymbol J,
    &
    \delta \boldsymbol J &\doteq \sum_s q_s \left(
    \delta n_s u_{\| s} \vecb
    + \intw \ringavg{ \boldsymbol{w} \, \delta f_{1s}}\right),
\end{align}
where the perturbed current contains contributions from density fluctuations advected by the equilibrium flow and current from particle motion relative to it.
Since $\boldsymbol{u}_E$ is common to all species (see \S\ref{subsec2:EquilibriumForces}), only the parallel flows $u_{\parallel s}$ advect the density fluctuations.

We now project \eqref{eq:GK-Ampere-Law} both along and across the equilibrium magnetic field to obtain the two magnetic constraints required to close the gyrokinetic version of the Maxwell–Boltzmann system.
To first order in $\epsilon$, projecting Ampère's law along the equilibrium magnetic field gives
\begin{equation}
\label{eq:GK-parallel-Ampere}
\begin{aligned}
    \nabla_\perp^2 \delta A_\parallel &= - \frac{4 \pi}{c} \delta J_\parallel,
    & \qquad
    \delta J_\parallel &= \sum_s q_s \left( \delta n_s u_{\parallel s} + \intw  w_\parallel \ringavg{\delta f_{1s}} \right).
\end{aligned}
\end{equation}
For the perpendicular projection, to first order in $\epsilon$, we have
\begin{align}
\label{eq:perp-current-from-Bpar}
    \delta \boldsymbol J_\perp &= - \frac{c}{4 \pi} \vecb \times \bnabla_\perp \delta B_\parallel,
    &
    \delta \boldsymbol{J}_\perp &= \sum_s q_s \intw\, \ringavg{ \boldsymbol{w}_\perp h_s },
\end{align}
where the particular response does not contribute because it is gyrotropic at fixed particle position.
Using both the identity $\partial \boldsymbol{w} / \partial \vartheta = \vecb \times \boldsymbol{w}$ and the chain rule \eqref{eq:gyroangle-chain-rule}, we apply $\bnabla_\perp \cdot \left( \vecb \times \, \cdot \, \right)$ and integrate by parts in gyroangle to obtain the perpendicular pressure balance constraint \citep{Roach_2005_PPCF}
\begin{equation}
\label{eq:gyrokinetic-perp-Ampere-law}
    \nabla_\perp^2 \left( \frac{B_0 \delta B_\parallel}{4 \pi} \right) + \bnabla_\perp \bnabla_\perp : \delta \mathsfbi{P}_{\perp}^{\rm kin} = 0,
    \qquad
    \delta \mathsfbi{P}_{\perp}^{\rm kin} \doteq \sum_s m_s \int \dd^3 \boldsymbol{w} \, \ringavg{ \boldsymbol{w}_\perp \boldsymbol{w}_\perp h_s }.
\end{equation}
The compressive magnetic-pressure perturbation is therefore balanced by the perpendicular kinetic-pressure perturbation carried by the non-adiabatic response. Note that
our low-frequency ordering excludes fast-magnetosonic waves \citep{Howes_2006, Schekochihin_2009}.

%===================================================
\section{Second order of the perturbative expansion}
\label{sec:2ndOrder}
%===================================================

We now tackle the second and final order in this expansion.
As at first order, we first separate the equilibrium balance from the fluctuations, then derive the gyrokinetic equation in guiding-center variables. Collecting all terms of second order in $\epsilon$ gives
\begin{equation}
\label{eq:Boltzmann2}
\begin{split}
    &\pd{\delta f_{1s}}{t} + \left( \boldsymbol{u}_{0s} + w_\parallel \vecb \right) \cdot \bnabla \delta f_{1s}
    +
    \left( \boldsymbol{u}_{0s} + \boldsymbol{w} \right) \cdot \bnabla F_{1s}
    +
    \boldsymbol{w}_\perp \cdot \bnabla \delta f_{2s} \\
    &+
    \left[ \boldsymbol{a}_{1s} + \delta\boldsymbol{a}_{1s}
    - \left( \boldsymbol{u}_{0s} + \boldsymbol{w} \right) \cdot \bnabla \boldsymbol{u}_{0s} \right] \cdot\pd{\left( F_{1s} 
    + \delta f_{1s} \right)}{\boldsymbol{w}}
    + \delta\boldsymbol{a}_{2s}\cdot\pd{F_{0s}}{\boldsymbol{w}} \\
    &- \Omega_s \pd{F_{2s}}{\vartheta} - \Omega_s \left. \pd{\delta f_{2s}}{\vartheta} \right|_{ \boldsymbol{r}, w_\parallel, w_\perp} 
    = \mathcal{C}^{\rm eff} \left[ F_{0s} + F_{1s} + \delta f_{1s} \right],
\end{split}
\end{equation}
where the second-order fluctuating acceleration is
\begin{equation}
\label{eq:second-fluct-acceleration}
    \delta\boldsymbol{a}_{2s} = -\frac{q_s}{m_s}\left[
    \vecb\left(\vecb\cdot\bnabla\chi_s\right)
    + \frac{1}{c} \pd{\delta \boldsymbol{A}}{t}
    + \frac{\boldsymbol{u}_{0s} + w_\parallel \vecb}{c} \cdot \bnabla \delta \boldsymbol{A}
    + \frac{\delta A_j}{c}\bnabla u_{0s,j}\right],
\end{equation}
where summation is implied over the repeated index $j$.

%---------------------------------
\subsection{Equilibrium balance}
\label{subsec:2ndOrderEquilibrium}
%---------------------------------

By averaging \eqref{eq:Boltzmann2} over the turbulent fluctuations, we obtain the equilibrium balance that the effective collision term must satisfy
\begin{equation}
\label{eq:Boltzmann2-eq}
\begin{split}
    &\left( \boldsymbol{u}_{0s} + \boldsymbol{w} \right) \cdot \bnabla F_{1s}
    +
    \left[ \boldsymbol{a}_{1s} - \left( \boldsymbol{u}_{0s} + \boldsymbol{w} \right) \cdot \bnabla \boldsymbol{u}_{0s} \right] \cdot \pd{F_{1s}}{\boldsymbol{w}}
    + \turbavg{ \delta \boldsymbol{a}_{1s} \cdot \pd{\delta f_{1s}}{\boldsymbol{w}} } \\
    &- \Omega_s \pd{F_{2s}}{\vartheta}
    = \mathcal{C}^{\rm eff} \left[ F_{0s} + F_{1s} \right].
\end{split}
\end{equation}
Solving this balance \eqref{eq:Boltzmann2-eq} is equivalent to solving the neoclassical transport problem \citep[see e.g.,][]{Hinton_1976, Helander_2002}.
Given the unknown form of the prescribed background, and the fact that the solution is not required to describe the evolution of the turbulent perturbations, we choose not to solve it here.

%----------------------------------
\subsection{Fluctuating balance}
\label{subsec:2ndOrderFluctuations}
%----------------------------------

Subtracting \eqref{eq:Boltzmann2-eq} from \eqref{eq:Boltzmann2} gives
\begin{equation}
\label{eq:Boltzmann2-fluct}
\begin{split}
    &  \pd{ \delta f_{1s}}{t} + \left( \boldsymbol{u}_{0s} + w_\parallel \vecb \right) \cdot \bnabla  \delta f_{1s} + \boldsymbol{w}_\perp\cdot\bnabla\delta f_{2s}
    + \left[ \boldsymbol{a}_{1s} - \left( \boldsymbol{u}_{0s} + \boldsymbol{w} \right) \cdot \bnabla \boldsymbol{u}_{0s} \right] \cdot \pd{\delta f_{1s}}{\boldsymbol{w}} \\
    &+ \delta \boldsymbol{a}_{2s} \cdot \pd{F_{0s}}{\boldsymbol{w}}
    + \delta \boldsymbol{a}_{1s}  \cdot \pd{\left( F_{1s} + \delta f_{1s} \right)}{\boldsymbol{w}}
    - \Omega_s \left. \pd{\delta f_{2s}}{\vartheta} \right|_{ \boldsymbol{r}, w_\parallel, w_\perp} \\
    &= \turbavg{ \delta \boldsymbol{a}_{1s} \cdot \pd{\delta f_{1s}}{\boldsymbol{w}} } 
    + \mathcal{C}^{\rm eff} \left[ \delta f_{1s} \right].
\end{split}
\end{equation}
Here, $\mathcal{C}^{\rm eff}[\delta f_{1s}]$ denotes the second-order part of the full collision and source response with its turbulent mean subtracted.
The gyroangle identity \eqref{eq:gyroangle-chain-rule} gives
\begin{equation}
    - \Omega_s \left. \pd{\delta f_{2s}}{\vartheta} \right\vert_{\Rs, w_\parallel, w_\perp}
    =
    - \Omega_s \left. \pd{\delta f_{2s}}{\vartheta} \right|_{\boldsymbol{r}, w_\parallel, w_\perp} + \boldsymbol{w}_\perp \cdot \bnabla_\perp \delta f_{2s} + \mathcal{O} \left( \epsilon^3 \absOmega{s} F_{0s} \right),
\end{equation}
so the terms in $\delta f_{2s}$ vanish upon gyroaveraging at fixed $\Rs$.

%------------------------------------
\subsection{Guiding-center variables}
\label{subsec:GuidingCenterVariables}
%------------------------------------

We have thus far described velocity space with $(w_\parallel, w_\perp, \vartheta)$, in which the first-order response \eqref{eq:particular-response} is explicit.
For the remainder of this paper, we adopt the guiding-center variables $(\Rs, w_\parallel, \mu_s, \vartheta)$, with the magnetic moment
\begin{equation}
\label{eq:magnetic-moment}
    \mu_s \doteq \frac{m_s w_\perp^2}{2 B_0}.
\end{equation}
In these variables, $h_s$ remains independent of $\vartheta$ (\S\ref{subsec:1stOrderFluctuations}), and gyroaveraging \eqref{eq:Boltzmann2-fluct} at fixed $\Rs$ removes the fast gyromotion.
Below, gyroaverages are taken at fixed $\mu_s$, which differs from the fixed-$w_\perp$ average of \S\ref{subsec:gyroaverages} only at subleading order, and spatial derivatives are taken with respect to $\Rs$ at fixed $w_\parallel$ and $\mu_s$.

We first introduce the effective force $\boldsymbol{F}_s$ acting on the guiding-center to first order in~$\epsilon$:
\begin{equation}
    \label{eq:effective-force-gk}
    \boldsymbol{F}_s = q_s E_{0\parallel}\vecb + m_s\boldsymbol{g}-\mu_s\pd{B_0}{\Rs} - m_s \left( \boldsymbol{u}_{0s} + w_\parallel \vecb \right) \cdot \pd{}{\Rs} \left( \boldsymbol{u}_{0s} + w_\parallel \vecb \right).
\end{equation}
Along the field, $\boldsymbol{F}_s$ accelerates the guiding centers through the parallel electric field and the mirror force.
Across the field, it makes them drift with velocity
\begin{equation}
\label{eq:drift-eq}
    \boldsymbol{v}_{{\rm d}s} \doteq \frac{\boldsymbol{F}_s \times \vecb}{m_s \Omega_s}.
\end{equation}
This single expression contains all the familiar equilibrium drifts: the gravitational drift from $\boldsymbol{g}$, the grad-$B$ drift from the magnetic-moment force, the curvature drift from the $w_\parallel^2\bkappa$ part of the inertial term, and the centrifugal and Coriolis drifts from the acceleration and shear of the outflow.
The equilibrium $\boldsymbol{E} \times \boldsymbol{B}$ drift is the only one missing from $\boldsymbol{v}_{{\rm d}s}$: it is part of the flow $\boldsymbol{u}_{0s}$, and enters instead through the advection term $\boldsymbol{u}_{0s} \cdot \partial / \partial \Rs$ of the characteristic derivative \eqref{eq:gk-characteristic-derivative}.
Likewise, the gyroaveraged potential $\Ringavg{\chi_s}$ generates the fluctuating perpendicular drift
\begin{equation}
\label{eq:drift-fluct}
    \Ringavg{\boldsymbol{v}_{\chi s}} \doteq \frac{c}{B_0} \vecb \times \pd{\Ringavg{\chi_s}}{\Rs}.
\end{equation}

We also define the effective magnetic-field direction
\begin{align}
\label{eq:gk-geometric-direction}
    \vecb_s^\star &\doteq \vecb + \frac{\vecb}{\Omega_s} \times \left[ \left( \Curl{\boldsymbol{u}_{0s}} \right) \times \vecb + w_\parallel \bkappa \right],
    &
    \vecb_s^\star \cdot \vecb &= 1,
\end{align}
which is the equilibrium magnetic field direction, corrected by the outflow vorticity and magnetic curvature.
From this, we build the guiding-center Poisson bracket \citep{Poisson_1833, Littlejohn_1981, Littlejohn_1983, Brizard_2007}.
To first order in $\epsilon$, we have
\begin{equation}
\label{eq:Poisson-bracket}
    \left\{ a, b \right\}_{\Rs} \doteq
    \frac{\vecb}{\Omega_s} \cdot \left( \pd{a}{\Rs} \times \pd{b}{\Rs} \right)
    + \vecb_s^\star \cdot \left( \pd{a}{w_\parallel} \pd{b}{\Rs} - \pd{a}{\Rs} \pd{b}{w_\parallel} \right).
\end{equation}
Finally, the derivative along the gyrokinetic characteristics in phase space is
\begin{equation}
\label{eq:gk-characteristic-derivative}
    \dt{} \doteq \pd{}{t}
    + \left( \boldsymbol{u}_{0s} + w_\parallel \vecb + \boldsymbol{v}_{{\rm d}s} + \Ringavg{\boldsymbol{v}_{\chi s}} \right) \cdot \pd{}{\Rs}
    + \frac{\boldsymbol{F}_s \cdot \vecb}{m_s} \pd{}{w_\parallel}.
\end{equation}
It collects the time derivative, spatial advection due to outflow, parallel streaming, and drifts, as well as parallel acceleration due to the equilibrium force $\boldsymbol{F}_s$.

%------------------------------------
\subsection{The gyrokinetic equation}
\label{subsec:GyrokineticEquation}
%------------------------------------

Given these definitions, we obtain the gyrokinetic equation as follows.
We substitute the first-order equilibrium balance \eqref{eq:Boltzmann1-eq} into the gyroaverage --- taken at fixed guiding center --- of \eqref{eq:Boltzmann2-fluct}, then integrate by parts in $\vartheta$ to eliminate the explicit dependence on $F_{1s}$.
We then expand the perturbed distribution function as $\delta f_{1s} = h_s + \delta f_{1s}^{\rm p}$, using the decomposition \eqref{eq:particular-response}.
Differentiating the particular response and combining it with the fluctuating-force terms already present in \eqref{eq:Boltzmann2-fluct} cancels the equilibrium-transport terms introduced by the substitution above.
Readers interested in the details of this derivation may find them in Appendix~\ref{app:gyrokinetic-derivation}.
To second order in $\epsilon$, we finally obtain the gyrokinetic equation:
\begin{equation}
\label{eq:gyrokinetic-fluct}
    \dt{} \left( h_s - \frac{q_s \Ringavg{\chi_s}}{\TperpEff} F_{0s} \right)
    =
    - \frac{q_s}{m_s} \left\{ \Ringavg{\chi_s}, F_{0s} \right\}_{\Rs}
    + \Ringavg{\mathcal{C}_{\rm gk}^{\rm eff}[\delta f_{1s}]}.
\end{equation}
Equation~\eqref{eq:gyrokinetic-fluct} is the central result of this work.
Despite the arbitrary geometry, its structure remains simple.
On the left-hand side, the non-adiabatic and gyroaveraged Boltzmann responses evolve along the gyrokinetic characteristics \eqref{eq:gk-characteristic-derivative}: advection by the outflow, parallel streaming, the equilibrium drifts $\boldsymbol{v}_{{\rm d}s}$, the fluctuating drift $\Ringavg{\boldsymbol{v}_{\chi s}}$, and parallel acceleration by the equilibrium force $\boldsymbol{F}_s$.
On the right-hand side, the first term is the drive by the equilibrium, written as the guiding-center Poisson bracket.
The first term of this bracket, $- \Ringavg{\boldsymbol{v}_{\chi s}} \cdot \partial F_{0s} / \partial \Rs$, is the usual advection of equilibrium gradients by the fluctuating drift, while its remaining terms couple the gyroaveraged parallel electric field and $\Ringavg{\delta A_\parallel}$ to the derivatives of $F_{0s}$ in velocity space and along the field.
In the homogeneous limit, combined with the parallel streaming of the Boltzmann response, they reduce to the pressure-anisotropy drive of slab gyrokinetics (see \S\ref{subsec:homogeneous-slab}).
Finally, the last term collects the collisional relaxation of the fluctuations and the response of the sustaining source.

Substituting $\delta f_{1s} = h_s + \delta f_{1s}^{\rm p}$ into the field equations of \S\ref{sec:FieldEquations} allows us to express them only in terms of $h_s$ and the electromagnetic potentials, viz.,
\begin{subequations}
\label{eq:GK-field-equations}
\begin{align}
    \label{eq:GK-field-QN}
    &\sum_s q_s \intw \ringavg{h_s}
    = \sum_s q_s^2 \intw \frac{F_{0s}}{\TperpEff} \left( \delta \phi_s' + \DeltaEff \frac{w_\parallel \delta A_\parallel}{c} \right),
    \\
    &\sum_s q_s \intw (u_{\parallel s} + w_\parallel) \ringavg{h_s}
    = - \frac{c}{4 \pi}\nabla_\perp^2 \delta A_\parallel \label{eq:GK-field-Apar} \\
    & \hspace{5cm}+ \sum_s q_s^2 \intw (u_{\parallel s} + w_\parallel) \frac{F_{0s}}{\TperpEff} \left( \delta \phi_s' + \DeltaEff \frac{w_\parallel \delta A_\parallel}{c} \right), \nonumber 
    \\
    \label{eq:GK-field-Aperp}
    &\bnabla_\perp \bnabla_\perp : \sum_s m_s \intw \ringavg{\boldsymbol{w}_\perp \boldsymbol{w}_\perp h_s}
    = - \nabla_\perp^2 \left( \frac{B_0 \delta B_\parallel}{4 \pi} \right).
\end{align}
\end{subequations}
The left-hand sides collect the charge density, parallel current, and perpendicular pressure carried by the non-adiabatic response, while the right-hand sides contain the fields and the instantaneous response of the equilibrium.
For an equilibrium even in $w_\parallel$, the anisotropic response drops out of quasineutrality and enters only the parallel current (\S\ref{subsec:1stOrderFluctuations}).
This form is less physically transparent than that of \S\ref{sec:FieldEquations}, where the fields respond to the full charge density, current and pressure, but it makes explicit that \eqref{eq:gyrokinetic-fluct} and \eqref{eq:GK-field-equations} form a closed system, and is the natural starting point for any numerical implementation.

Finally, for the interested reader, Appendix~\ref{app:free-energy} derives the budget of the free energy, the quadratic invariant conserved by the nonlinear terms of \eqref{eq:gyrokinetic-fluct}.

%==============================
\section{Limits and reductions}
\label{sec:Limits}
%==============================

An equation as complex as \eqref{eq:gyrokinetic-fluct} cannot be trusted a priori, and we therefore devote space to recovering some familiar limits.
Namely, we first verify that our gyrokinetic system \eqref{eq:gyrokinetic-fluct}--\eqref{eq:GK-field-equations} reduces to both the homogeneous slab gyrokinetics of \citet{Kunz_2015, Kunz_2018} for an arbitrary gyrotropic equilibrium (\S\ref{subsec:homogeneous-slab}), and the rotating-tokamak gyrokinetics of \citet{Abel_2013} (\S\ref{subsec:AxisymmetricTokamak}).
We then derive a new reduced model for Alfvénic turbulence in an expanding flux tube that extends inhomogeneous RMHD \citep{David_2025} down to scales comparable to the ion Larmor radius (\S\ref{subsec:FLR-expansion}).

%--------------------------------------
\subsection{The homogeneous slab limit}
\label{subsec:homogeneous-slab}
%--------------------------------------

Sufficiently far away from the Sun, the equilibrium varies on scales large enough that the fluctuations themselves no longer vary appreciably on scales comparable to the equilibrium, viz., $l_\parallel\ll L$ (\S\ref{subsec:scale-separation}).
All terms involving equilibrium gradients are then smaller than parallel streaming by a factor $l_\parallel/L$.
We neglect these terms, and also take the plasma to be weakly collisional, $\nu_{\rm coll}\ll\omega$, so that a non-Maxwellian $F_{0s}$ is not relaxed on the fluctuation timescale and no source is needed to sustain it.
The gyrokinetic equation \eqref{eq:gyrokinetic-fluct} then reduces to that of \citet{Kunz_2015, Kunz_2018} for an arbitrary gyrotropic equilibrium:
\begin{equation}
\label{eq:slabGK}
\begin{split}
    &\left( \pd{}{t} + \boldsymbol{u}_{0s} \cdot \pd{}{\Rs} \right) \left( h_s - \frac{q_s \Ringavg{\chi_s}}{\TperpEff} F_{0s} \right)
    + \left( w_\parallel \vecb + \Ringavg{ \boldsymbol v_{\chi s}} \right) \cdot \pd{h_s}{\Rs} \\
    &\quad =
    - \DeltaEff w_\parallel \vecb \cdot \pd{}{\Rs} \frac{q_s \Ringavg{\chi_s}}{\TperpEff} F_{0s}.
\end{split}
\end{equation}
The field equations \eqref{eq:GK-field-equations} are unchanged.
Pressure anisotropy acts as an additional drive: the right-hand side of \eqref{eq:slabGK} vanishes for any isotropic $F_{0s}$, for which $\DeltaEff=0$, but otherwise feeds the fluctuations directly, as in the firehose and mirror instabilities \citep{Kunz_2015}. Relative drifts between species, which enter through $\delta\phi_s'$ and Ampère's law, can drive the fluctuations as well.

Further limits also follow from \eqref{eq:slabGK}: the drift-kinetic limit for $\rho_s\ll l_\perp$, as well as the electrostatic limit, in which magnetic fluctuations are neglected and quasineutrality alone determines $\delta\phi$.
Specific forms of $F_{0s}$ may also suit different regions of the solar wind.
An isotropic but non-Maxwellian distribution, such as a kappa distribution, is appropriate where pitch-angle scattering or wave--particle interactions reduce velocity-space anisotropy without fully thermalizing the plasma \citep{Maksimovic_2005, Saito_2007, Stverak_2008, Pierrard_2010, Livadiotis_2011}.
A bi-Maxwellian is commonly observed in the solar-wind core, where collisionless physics sustains the pressure anisotropy \citep{Marsch_2006, Hellinger_2006, Bale_2009, Maruca_2011}.
Finally, for a Maxwellian equilibrium, we recover the textbook equations of astrophysical gyrokinetics \citep{Howes_2006, Schekochihin_2009}.

%-----------------------------------------------------
\subsection{Axisymmetric tokamak limit}
\label{subsec:AxisymmetricTokamak}
%-----------------------------------------------------

\begin{figure}
    \centering
    \input{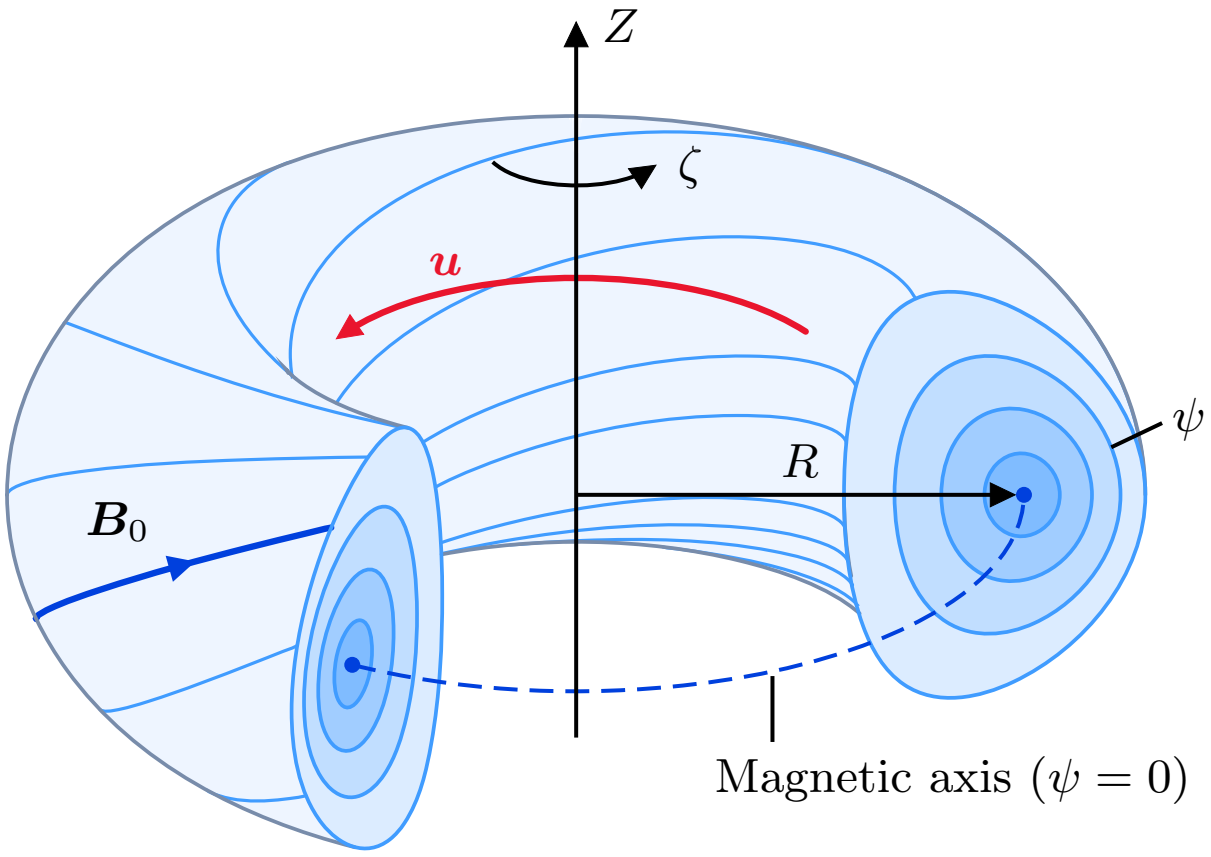}
    \caption{
        Schematic geometry of an axisymmetric tokamak.
        Nested flux surfaces $\psi = \mathrm{const}$ (shades of blue) surround the magnetic axis $\psi = 0$, and the equilibrium field lines $\boldsymbol B_0$ wind around the device on these surfaces.
        In cylindrical coordinates $\left( R, \zeta, Z \right)$, the equilibrium flow is purely toroidal, $\boldsymbol{u} = \Omega_\zeta \left( \psi \right) R^2 \bnabla \zeta$ (red), with a rotation rate $\Omega_\zeta$ that is constant on each flux surface.}
    \label{fig:tokamak}
\end{figure}

We now show that our equations are also able to capture the gyrokinetic theory of \citet{Abel_2013}, developed for rotating tokamak plasmas.
We neglect gravity and take nested axisymmetric flux surfaces labeled by the poloidal flux $\psi$, so that $\boldsymbol{B}_0=I(\psi)\bnabla\zeta+\bnabla\psi\times\bnabla\zeta$, where $R$ is the major radius, $\zeta$ the toroidal angle, and $I$ the toroidal field function (figure~\ref{fig:tokamak}) \citep{Boozer_2005}.
Readers wishing to compare directly to \citet{Abel_2013} should note that they work in terms of the toroidal angle $\phi = -\zeta$ and rotation rate $\omega = -\Omega_\zeta$.

At leading order, the equilibrium potential is a flux function $\Phi(\psi)$, with a small residual $\phi_0$ varying within each surface.
Since $R^2\bnabla\zeta\times\boldsymbol{B}_0=\bnabla\psi$, the leading electric drift is the perpendicular part of a rigid toroidal rotation with angular velocity $\Omega_\zeta=c\,\dd\Phi/\dd\psi$, and the decomposition of \S\ref{subsec2:EquilibriumForces} gives
\begin{equation}
    \boldsymbol{u}_s=\Omega_\zeta R^2\bnabla\zeta
    +\left(u_{\parallel s}-\frac{\Omega_\zeta I}{B_0}\right)\vecb
    +\mathcal{O}(\epsilon\vth{s}).
\end{equation}
Our framework leaves $F_{0s}$ arbitrary. \citet[\S\S~4.1 and 6.1]{Abel_2013}, however, order collisions to be comparable to the timescales of the fluctuations, viz., $\nu_{\rm coll}\sim\omega$, and ordering that we now impose. This, by Boltzmann's $H$ theorem, forces $F_{0s}$ to be a Maxwellian rotating rigidly with each flux surface. This fixes $u_{\parallel s}=\Omega_\zeta I/B_0$, so all species share the toroidal flow $\boldsymbol{u}=\Omega_\zeta(\psi)R^2\bnabla\zeta$.
In the rotating frame, the particle energy is then
\begin{equation}
    \varepsilon_s \doteq \frac{m_s w_\parallel^2}{2} + \mu_s B_0 + q_s \phi_0 - \frac{m_s \Omega_\zeta^2 R^2}{2},
\end{equation}
and the equilibrium distribution is \citep{Hinton_1985, Hinton_1999, Helander_2002}
\begin{equation}
    F_{0s} \left( \psi, \varepsilon_s \right) = N_s(\psi) \left( \frac{m_s}{2\pi T_s(\psi)} \right)^{3/2} \exp \left[- \frac{\varepsilon_s}{T_s(\psi)}\right],
\end{equation}
where $N_s(\psi)$ is related to the true particle density and $T_s(\psi)$ is the temperature of species $s$.
The residual field $\boldsymbol{E}_0+\boldsymbol{u}\times\boldsymbol{B}_0/c=-\bnabla\phi_0$ drives a first-order $\boldsymbol{E}\times\boldsymbol{B}$ drift. \citet{Abel_2013} include it in their equilibrium drift, and we adopt the same convention below.
Finally, with sources and interspecies temperature equilibration entering only at transport order, $\mathcal{C}^{\rm eff}[F_{0s}]$ vanishes to first order in $\epsilon$. The field-dependent corrections in the effective collision operator [see \eqref{eq:app-a-effective-source}] then drop out, and the effective collision term reduces to $\mathcal{C}_{L}[h_s]$, the Landau operator linearized about $F_{0s}$.

To compare with \citet{Abel_2013}, we include the residual $\boldsymbol{E}\times\boldsymbol{B}$ drift in the equilibrium drift $\boldsymbol{v}_{{\rm d}s}$, so that the flow in \eqref{eq:gk-characteristic-derivative} is the rigid rotation $\boldsymbol{u}$, and use the rotating-frame energy $\varepsilon_s$ instead of $w_\parallel$ as velocity variable.
Since $\boldsymbol{F}_s \cdot \vecb = - \vecb \cdot \partial \varepsilon_s / \partial \Rs$, the parallel acceleration in \eqref{eq:gk-characteristic-derivative} is absorbed by this change of variables, and the remaining $\partial / \partial \varepsilon_s$ terms acting on $h_s$ are third order.
The characteristic derivative thus reduces to
\begin{equation}
    \dt{} = \pd{}{t} + \left( \boldsymbol{u} + w_\parallel \vecb + \boldsymbol{v}_{{\rm d}s} + \Ringavg{\boldsymbol{v}_{\chi s}} \right) \cdot \pd{}{\Rs},
\end{equation}
at fixed $(\varepsilon_s, \mu_s)$.
Since $\boldsymbol{u} \cdot \partial F_{0s} / \partial \Rs = 0$ by axisymmetry, the gyrokinetic equation \eqref{eq:gyrokinetic-fluct} becomes
\begin{equation}
\label{eq:axisymmetric-tokamak-gk}
\begin{split}
    &\left( \pd{}{t} + \boldsymbol{u} \cdot \pd{}{\Rs} \right) \left( h_s - \frac{q_s \Ringavg{\chi_s}}{T_s} F_{0s} \right)
    + \left( w_\parallel \vecb + \boldsymbol{v}_{{\rm d}s} + \Ringavg{\boldsymbol{v}_{\chi s}} \right) \cdot \pd{h_s}{\Rs} \\
    &\quad = \Ringavg{\mathcal{C}_{L} \left[ h_s \right]}
    -\left[ \pd{F_{0s}}{\psi} + \frac{m_s F_{0s}}{T_s} \left( \frac{I w_\parallel}{B_0} + \Omega_\zeta R^2 \right) \frac{\dd \Omega_\zeta}{\dd \psi} \right] \Ringavg{\boldsymbol{v}_{\chi s}} \cdot \bnabla \psi,
\end{split}
\end{equation}
which is equation~(144) of \citet{Abel_2013}.

%---------------------------------------------
\subsection{FLR-MHD in an expanding flux tube}
\label{subsec:FLR-expansion}
%---------------------------------------------

We now apply our general theory to the simplest geometry relevant to the young solar wind: a thin, straight, untwisted flux tube that expands along its length.
This idealizes the open, superradially expanding field of coronal holes, from which the fast wind originates \citep{Krieger_1973, DeForest_1997, DeForest_2001, Cranmer_2009}.
Our aim is a reduced model that captures both the reflection of Alfvén waves by the large-scale gradients and ion finite-Larmor-radius physics.
We obtain it by taking the FLR-MHD limit of \citet{Meyrand_2021}, but now generalized to a background that varies along the tube, and show that at long wavelengths it reduces to the inhomogeneous RMHD equations.

%-----------------------------------------
\subsubsection{Equilibrium and ordering}
%-----------------------------------------

The domain in question is taken to have a square cross-section that expands with the field lines \citep{Perez_2013, David_2025}, and all equilibrium profiles depend only on the distance along it.
The equilibrium consists of isotropic proton and electron Maxwellians with common density $n_0$ and outflow velocity $\boldsymbol{u}_{0s} = u_0\vecb$.
Both temperatures may vary along the tube, subject to the mean kinetic balances.
Conservation of magnetic and particle flux gives $n_0u_0/B_0=\mathrm{const}$.
Following \citet{David_2025}, we use the field-line \citep{Clebsch_1871} coordinates $\boldsymbol X=(B_0/B_{\rm ref})^{1/2}\boldsymbol{r}_\perp$, where $\boldsymbol{r}_\perp$ is the position perpendicular to the tube axis, measured from that axis, and $B_{\rm ref}$ is the field strength at a reference location along the tube.
These coordinates are constant along the equilibrium field lines, so that $\bnabla_\perp=(B_0/B_{\rm ref})^{1/2}\bnabla_{\boldsymbol X}$ and $\vecb\cdot\bnabla$ acts at fixed $\boldsymbol X$.

We order the perpendicular wavelengths of the fluctuations to be comparable to the ion Larmor radius, assume that both species have comparable temperatures, and order the outflow velocity to be comparable to the thermal speed of the ions, viz.,
\begin{equation}
\label{eq:tube-ordering-scales}
    k_\perp\rho_i \sim \frac{T_i}{T_e}
    \sim \frac{u_0}{\vth{i}} \sim 1,
\end{equation}
while the magnetic fluctuation amplitude and anisotropy satisfy
\begin{equation}
\label{eq:tube-ordering-amplitude}
    \frac{|\delta\boldsymbol B_\perp|}{B_0}
    \sim \frac{|k_\parallel|}{k_\perp} \sim \epsilon \ll \sqrt{\beta_i}.
\end{equation}
We take the plasma to be at low beta, $m_e/m_i\ll\beta_e\ll1$, and retain ion finite-Larmor-radius effects while neglecting electron inertia.
Since $\vth{i}/v_A=\sqrt{\beta_i}$, where $v_A=B_0/\sqrt{4\pi m_i n_0}$ is the Alfvén velocity, advection by the sonic outflow is then an $\mathcal O(\sqrt{\beta_i})$ correction to Alfvén-wave propagation.
Retaining it requires the electrons to be isothermal to the same accuracy, $\omega/|k_\parallel|\vth{e}\ll\sqrt{\beta_i}$, which holds at the ion Larmor scale for $m_e/m_i\ll\beta_e^2$.
The model is therefore formally restricted to the sub-Alfvénic region, $u_0/v_A\sim\sqrt{\beta_i}\ll1$, although its long-wavelength limit [see \eqref{eq:tube-elsasser}] holds for arbitrary $u_0/v_A$.

%-----------------------------------------
\subsubsection{Electron and ion closures}
\label{subsec2:tube-closures}
%-----------------------------------------

We neglect Coulomb collisions in the fluctuations and take the electron pressure to be isotropic, adopting the isothermal closure $\delta p_e = T_e \delta n_e$ while allowing $T_e$ to vary along the tube.
Such a temperature profile must be sustained by the source, which, through $\mathcal{C}_{\rm gk}^{\rm eff}$ [see \eqref{eq:app-a-effective-source}], also acts on the electron fluctuations.
We take this support to act per particle, i.e., in proportion to the local electron density: by \eqref{eq:Boltzmann1-eq}, it then cancels the action of the equilibrium operator on $F_{0e}$ in $(\delta n_e / n_0) F_{0e}$, without injecting particles or exerting a parallel force.
Provided that the initial and incoming distributions carry no independent electron temperature or entropy perturbation, the even part of $\delta f_{1e}$ is simply $(\delta n_e / n_0) F_{0e}$, so the electrons remain isothermal, $\delta T_e = 0$, even though $T_e$ varies along the tube.

For ions, the residual equilibrium acceleration is of order $\vth{i}^2/L$, with no imposed transverse force at this order.
We assume no ion entropy mode, whether initial, incoming or driven, and no independently driven parallel ion flow. The ions then respond to the fluctuations only through their finite Larmor radius: $\Ringavg{\delta f_{1i}}=0$ at leading order, that is, $h_i=e\Ringavg{\chi_i}F_{0i}/T_i$.
Note that this also requires the entropy forcing to have no even part in $w_\parallel$ through relative order $\sqrt{\beta_i}$, so that the first parallel correction is odd and its density moment vanishes.

%-----------------------------------------
\subsubsection{Field equations}
%-----------------------------------------

Since both species share the flow $u_0\vecb$, the moving-frame potential $\delta\phi'=\delta\phi-u_0\delta A_\parallel/c$ is species-independent.
At low beta, perpendicular pressure balance \eqref{eq:GK-field-Aperp} gives $\delta B_\parallel/B_0\sim\beta_i\,\delta n_e/n_0$, so magnetic compressions are negligible when compared with the Alfvénic ones, and the fluctuations reduce to the $\boldsymbol{E}\times\boldsymbol{B}$ drift and the perpendicular magnetic perturbation,
\begin{align}
    \delta \boldsymbol{u}_\perp &\doteq \frac{c}{B_0} \vecb \times \bnabla_\perp \delta \phi',
    &
    \delta \boldsymbol{B}_\perp &\doteq - \vecb \times \bnabla_\perp \delta A_\parallel.
\end{align}
Quasineutrality \eqref{eq:GK-field-QN} equates the electron density to that of the ions. With the ion response of \S\ref{subsec2:tube-closures}, it gives
\begin{equation}
\label{eq:tube-quasineutrality}
    \frac{\delta n_e}{n_0} = - \frac{e}{T_i} \left( 1 - \hat{\Gamma}_0 \right) \delta \phi'.
\end{equation}
The first term in parentheses is the local Boltzmann response, while the successive gyroaverages of \S\ref{subsec:gyroaverages}, at fixed guiding center and then at fixed particle position, give rise to the second term, where $\hat\Gamma_0$ can be expressed in Fourier space as $\hat\Gamma_0 = \mathrm I_0(k_\perp^2\rho_i^2/2)\exp(-k_\perp^2\rho_i^2/2)$, and $\mathrm I_0$ is the modified Bessel function of the first kind \citep{Abramowitz_1964}.

While the parallel current is carried by the electrons alone, the ion correction that is odd in $w_\parallel$ is of relative order $|k_\parallel|\vth{i}/\omega\sim\vth{i}/v_A$, so the ion flow is smaller than the electron flow by $\mathcal O(\beta_i)$. The convection current $\sum_s q_s\delta n_s u_0$ therefore vanishes by quasineutrality, and parallel Ampère's law \eqref{eq:GK-field-Apar} then reduces to
\begin{equation}
\label{eq:tube-ampere}
    \delta u_{\parallel e} = \frac{c}{4 \pi e n_0} \nabla_\perp^2 \delta A_\parallel.
\end{equation}

%-----------------------------------------
\subsubsection{Reduced equations}
%-----------------------------------------

The system is closed by electron continuity and parallel force balance, which we write in terms of the material derivative, the long-wavelength fluid analogue of \eqref{eq:gk-characteristic-derivative}, and the derivative along the perturbed field,
\begin{align}
    \frac{\dd}{\dd t} &\doteq \pd{}{t} + \left( u_0 \vecb + \delta \boldsymbol{u}_\perp \right) \cdot \bnabla,
    &
    \nabla_\| &\doteq \vecb \cdot \bnabla + \frac{\delta \boldsymbol{B}_\perp}{B_0} \cdot \bnabla_\perp.
\end{align}
Continuity is shaped by the expansion of the tube: its cross-section grows as $B_0^{-1}$, so the parallel electron flux enters as $B_0\nabla_\parallel(n_0\delta u_{\parallel e}/B_0)$. Because the support injects no particles, mean continuity, $n_0u_0/B_0=\mathrm{const}$, then allows the advection to act directly on $\delta n_e/n_0$. Since $\hat\Gamma_0$ itself varies along the tube, this derivative acts on the full density response \eqref{eq:tube-quasineutrality} rather than on $\delta\phi'$ alone.

Since the electrons are massless, their parallel momentum balance reduces to a balance between the parallel electric field and the pressure gradient, with no contribution from collisions or from the support (\S\ref{subsec2:tube-closures}):
\begin{equation}
\label{eq:tube-electron-force}
    -e E_\parallel = \frac{\nabla_\parallel p_e}{n_e}
    = \nabla_\parallel T_e + T_e \nabla_\parallel \ln n_e,
\end{equation}
where $n_e=n_0+\delta n_e$ and $p_e=n_e T_e$.
Written per particle, as on the right, its equilibrium part absorbs the background temperature gradient.
Because the equilibrium varies only along $\vecb$, none of its gradients couples to $\delta\boldsymbol{B}_\perp$, and the fluctuating part reduces to $-e\,\delta E_\parallel=T_e\nabla_\parallel(\delta n_e/n_0)$.
Expressing $\delta E_\parallel$ in terms of $\delta\phi=\delta\phi'+u_0\delta A_\parallel/c$, we arrive at
\begin{subequations}
\label{eq:tube-krehm-fluid}
\begin{align}
    \frac{\dd}{\dd t} \frac{\delta n_e}{n_0} +\frac{B_0}{n_0} \nabla_\parallel \left( \frac{n_0 \delta u_{\parallel e}}{B_0} \right) &= 0,\\
    \left( \pd{}{t} + u_0 \vecb \cdot \bnabla + \vecb \cdot \bnabla u_0 \right) \delta A_\parallel
    &= - c \nabla_\parallel \delta\phi' + \frac{c T_e}{e} \nabla_\parallel \left(\frac{\delta n_e}{n_0}\right),
\end{align}
\end{subequations}
where the advection and flow-gradient terms on the left both come from $\nabla_\parallel(u_0\delta A_\parallel)$, whose perturbed-field part vanishes.
With \eqref{eq:tube-quasineutrality} and \eqref{eq:tube-ampere}, these equations form a closed system, which reduces to the FLR-MHD system of \citet{Meyrand_2021}, the zero-electron-inertia limit of the reduced fluid-kinetic equations of \citet{Zocco_2011,Adkins_2024}, for homogeneous profiles and $u_0=0$.

%-----------------------------------------
\subsubsection{Long-wavelength limit: inhomogeneous RMHD}
%-----------------------------------------

At scales much larger than the ion Larmor radius, the system \eqref{eq:tube-krehm-fluid} should reduce to inhomogeneous RMHD; let us show that this is indeed the case.
For $k_\perp\rho_i\ll1$, expanding $1-\hat\Gamma_0$ in \eqref{eq:tube-quasineutrality} gives, at leading order, the ion polarization density
\begin{equation}
\label{eq:tube-density-lw}
    \frac{\delta n_e}{n_0}
    =\frac{m_i c^2}{eB_0^2}\nabla_\perp^2\delta\phi'.
\end{equation}
For $T_e\sim T_i$, the electron-pressure term in the induction equation is then smaller by $k_\perp^2\rho_i^2$ and drops out. Substituting \eqref{eq:tube-density-lw} and \eqref{eq:tube-ampere} into \eqref{eq:tube-krehm-fluid} gives the vorticity and ideal induction equations
\begin{subequations}
\label{eq:tube-vorticity-induction}
\begin{align}
    \frac{m_i c^2}{e} \frac{\dd}{\dd t} \left( \frac{1}{B_0^2} \nabla_\perp^2 \delta\phi' \right)
    + \frac{c B_0}{4 \pi e n_0} \nabla_\parallel \left( \frac{1}{B_0} \nabla_\perp^2 \delta A_\parallel \right)
    &= 0, \\
    \left( \pd{}{t} + u_0 \vecb \cdot \bnabla + \vecb \cdot \bnabla u_0 \right) \delta A_\parallel
    &= - c \nabla_\parallel \delta\phi'.
\end{align}
\end{subequations}

To bring these into Elsasser form,  we need two properties of the expanding tube.
First, $\nabla_\perp^2/B_0=\nabla_{\boldsymbol X}^2/B_{\rm ref}$, so the operator $\nabla_\perp^2/B_0$ acting on $\delta A_\parallel$ in the second term of the vorticity equation commutes with $\vecb\cdot\bnabla$ at fixed $\boldsymbol X$.
Second, the vorticity carries one more factor of $B_0^{-1}$, so its advection by the mean flow produces an extra term,
\begin{equation}
\label{eq:tube-advection-identity}
    \left(\pd{}{t} + u_0 \vecb \cdot \bnabla \right) \left(\frac{1}{B_0^2} \nabla_\perp^2 \delta \phi' \right)
    =\frac{1}{B_0^2} \nabla_\perp^2 \left[ \left( \pd{}{t} + u_0 \vecb \cdot \bnabla \right) \delta \phi' -u_0 \left( \vecb \cdot \bnabla \ln B_0 \right) \delta \phi' \right].
\end{equation}
With these, and with $\vecb\cdot\bnabla u_0=u_0\vecb\cdot\bnabla\ln(B_0/n_0)$ from particle conservation, we uncurl the vorticity equation
and combine it with the induction equation. In terms of the Elsasser fields $\boldsymbol Z^\pm=\delta\boldsymbol u_\perp\mp\delta\boldsymbol B_\perp/\sqrt{4\pi m_i n_0}$ \citep{Elsasser_1950}, with $\boldsymbol Z^+$ propagating outward, the result is
\begin{equation}
\label{eq:tube-elsasser}
    \begin{aligned}
    &\left[\pd{}{t}+(u_0\pm v_A)\vecb\cdot\bnabla\right]\boldsymbol Z^\pm
    -(u_0\mp v_A)\left(
    \frac{\boldsymbol Z^\pm}{4} \vecb \cdot \bnabla \ln n_0
    +\frac{\boldsymbol Z^\mp}{2} \vecb \cdot \bnabla \ln v_{\rm A} \right)\\
    &\qquad= - \boldsymbol Z^\mp \cdot \bnabla_\perp \boldsymbol Z^\pm - \bnabla_\perp P_\star,
    \end{aligned}
\end{equation}
where $P_\star$ is the total pressure divided by $m_i n_0$ and enforces $\bnabla_\perp\cdot\delta\boldsymbol u_\perp=0$.
In the second bracket, the first term changes the amplitude of each Elsasser field as the background density varies, as in WKB theory \citep{Hollweg_1990}.
The second couples $\boldsymbol Z^+$ to $\boldsymbol Z^-$, and is the non-WKB reflection that drives turbulence in the expanding solar wind \citep{Velli_1989, Zhou_1989, Cranmer_2005, Verdini_2007, Perez_2013}.
These are the inhomogeneous RMHD equations of \citet[equation~2.13]{David_2025}.
They also coincide with the flux-tube limit of the multiscale RMHD theory of \citet{Squire_2026}: for a straight, untwisted tube that expands isotropically and has no transverse gradients, the curvature, squashing, twist, and perpendicular-gradient terms of their general Elsasser equation (equation~18 of \citealt{Squire_2026}) vanish, and it reduces to their equation~19, which is \eqref{eq:tube-elsasser}.
\citet[App.~E]{Squire_2026} recover the Alfvénic part of multiscale RMHD from the local $\delta f$ gyrokinetics of magnetic-confinement fusion, in the collisional, long-wavelength limit and without field-aligned flow or parallel gradients of density and pressure, which that equilibrium does not support.
For $u_0 = 0$ and uniform $n_0$, \eqref{eq:tube-vorticity-induction} indeed reduces to their equations~(E30) and (E33) with $\bkappa = 0$.
Our derivation retains both the outflow and the parallel stratification at leading order, and therefore provides the gyrokinetic counterpart of the full flux-tube limit, including advection by the outflow and the WKB term proportional to $\vecb\cdot\bnabla\ln n_0$.
It also extends this limit down to scales comparable to the ion Larmor radius, where finite-Larmor-radius effects, absent from multiscale RMHD, control the helicity barrier.

%===============================
\section{Summary and discussion}
\label{sec:Discussion}
%===============================

For a prescribed equilibrium in arbitrary magnetic geometry, we have derived a nonlinear gyrokinetic framework to study how an inhomogeneous background shapes the low-frequency cascade and the transfer of its energy to particles.
By ordering the parallel correlation length to be comparable to the equilibrium scale, $l_\parallel\sim L$, we retained the effects of the large-scale geometry and gradients on the cascade at leading order.
The resulting gyrokinetic equation \eqref{eq:gyrokinetic-fluct} combines finite-Larmor-radius effects, parallel streaming and phase mixing with equilibrium gradients, magnetic curvature and twist, sonic flows and gravity.
It is closed by the field equations \eqref{eq:GK-field-equations}, once the response of collisions and of the sustaining source to the fluctuations is specified.
The equilibrium distribution may have any gyrotropic velocity dependence, so the framework applies to the non-Maxwellian distributions routinely measured in the solar wind.
Its only constraint is to satisfy the stationary kinetic balances \eqref{eq:Boltzmann1-eq} and \eqref{eq:Boltzmann2-eq}, with a source supplying the exchanges required to maintain it.

The framework passes two consistency checks, each of which contains a family of established models.
With the additional scale separation $l_\parallel\ll L$ and weak collisionality, it reduces to the homogeneous slab gyrokinetics of \citet{Kunz_2015, Kunz_2018} for an arbitrary gyrotropic equilibrium (\S\ref{subsec:homogeneous-slab}).
For a Maxwellian equilibrium, this is the astrophysical gyrokinetics of \citet{Howes_2006} and \citet{Schekochihin_2009}, together with its fluid limits, kinetic reduced MHD above the ion Larmor scale and electron reduced MHD below it.
For a rotating axisymmetric tokamak, it recovers the gyrokinetic system of \citet{Abel_2013} (\S\ref{subsec:AxisymmetricTokamak}), which, without rotation, reduces to the standard local $\delta f$ gyrokinetics of magnetic-confinement fusion \citep{Frieman_1982}.
We then applied it to derive a new reduced model, \eqref{eq:tube-krehm-fluid}, for the low-beta Alfvénic cascade in a straight, expanding flux tube that is an idealized model for the open field region above coronal holes (\S\ref{subsec:FLR-expansion}).
This FLR-MHD model is valid on scales comparable to the ion Larmor radius, allows variation in the background temperatures of each species, and reduces to the inhomogeneous RMHD equations \eqref{eq:tube-elsasser} at long wavelengths.
It is designed to capture how reflection self-consistently sets the imbalance of the cascade, and hence the formation of the helicity barrier that controls ion heating in low-beta, imbalanced plasmas \citep{Meyrand_2021, Squire_2022, Adkins_2024}.
Being low-frequency, however, it describes the barrier but not the ion-cyclotron fluctuations through which the accumulated energy is eventually dissipated \citep{Squire_2022,Squire_2023}.

Applied to the young solar wind, this general gyrokinetic system allows us to study how magnetic geometry affects turbulent fluctuations and their kinetic responses.
At large scales, gradients of the Alfvén speed along the field reflect waves, while perpendicular gradients, curvature, and gravity couple Alfvénic and compressive fluctuations \citep{Squire_2026}.
Streaming, mirror forces, phase mixing, and finite-Larmor-radius effects then determine how these fluctuations exchange energy with the equilibrium distributions.
By influencing the nature of the fluctuations, geometry can modify the fraction of energy carried by compressive fluctuations, and hence how this energy is shared between ions and electrons, and between parallel and perpendicular motions.
These effects can be quantified by comparing different backgrounds compatible with the kinetic balances under the same wave injection at the base of the tube.
For each background, the momentum balance \eqref{eq:momentumBalance} identifies the forces supporting the outflow, and the associated free-energy balance [see \eqref{eq:balance}] lets us track the exchange of free energy between the background and the fluctuations.
Such studies can help interpret in situ measurements and identify signatures of specific kinetic or geometrical effects in different wind streams and regions of the heliosphere \citep{Klein_2017, Ervin_2024}.
With density, flow and composition profiles prescribed from observations, and the corresponding particle source in \eqref{eq:particleBalance}, we can follow the fluctuations along a flux tube and compare their evolution with observations of the same stream at different radii.
These applications could constrain the turbulent contributions to heating and acceleration.
Furthermore, coupling this framework to a transport model could help improve solar-wind predictions and contribute to space-weather forecasting.

%--------------------------------------------------------
\subsection{Reduced models and broader applications}
\label{subsec:reduced-models}
%--------------------------------------------------------

This general gyrokinetic system also provides a starting point for isolating specific mechanisms in reduced models.
For example, the expanding flux-tube model of §\ref{subsec:FLR-expansion} could be used, in the expanding-box formulation of \citet{David_2025}, to study how expansion and reflection modify the helicity barrier \citep{Meyrand_2021, Adkins_2024} in imbalanced turbulence.
More broadly, by retaining the ingredients relevant to a given physical question, we can build consistent reduced models for other settings.
These include curved coronal loops \citep{van_Ballegooijen_2017_loops}, smooth coronal-hole interfaces \citep{Heyvaerts_1983, Squire_2026}, and magnetic mirrors and dipoles \citep{Kobayashi_2009}.
Rotation and flow shear are relevant to accreting plasmas and tokamaks \citep{Quataert_2002, Kawazura_2022, Abel_2013}, where both flow shear \citep{Ivanov_2025} and magnetic geometry \citep{Adkins_2026} are known to control the turbulence, while stellarator geometries add fully three-dimensional magnetic shear and curvature without axisymmetry \citep{Maurer_2020}.
Comparing these settings would also help isolate the role of each ingredient in the dynamics of low-frequency turbulence, with our theory providing a unified description thereof.

%==========================================
%==========================================

\section*{Acknowledgments}
V.D. thanks B. D. G. Chandran, M. W. Kunz, and R. Meyrand for useful discussions at various stages of the project.
Claude (Anthropic) and Codex (OpenAI) were used to draft the text and to verify the main derivations with Lean~4 proofs. The authors checked all output and take full responsibility for the content.

\section*{Funding}
% This work was supported in part by NASA grant 80NSSC24K0171, NASA grant NNN06AA01C to the Parker Solar Probe FIELDS, NSF Grant PHY.~2512037, and the Walter and Constance Burke Research Initiation Award from Dartmouth College.
V.D. and M.Z. was supported by the NSF Grant PHY.~2512037, and the Walter and Constance Burke Research Initiation Award from Dartmouth College.
V.D. was also supported by NASA grant 80NSSC24K0171, NASA grant NNN06AA01C to the Parker Solar Probe FIELDS.
The work of T.A. was supported in part by the Laboratory Directed Research and Development (LDRD) Program at the Princeton Plasma Physics Laboratory for the U.S. Department of Energy under Contract No. DE-AC02-09CH11466.
The United States Government retains a non-exclusive, paid-up, irrevocable, world-wide license to publish or reproduce the published form of this manuscript, or allow others to do so, for United States Government purposes.
J.S. acknowledges the support of the Royal Society Te Ap\=arangi, through Marsden-Fund grant MFP-UOO2221.
E.Y. acknowledges the support of the National Aeronautics and Space Administration (NASA) under Grant Nos. 80NSSC24K0171, issued through the Heliophysics, Theory, Modeling, and Simulation Program; NNN06AA01C, issued through the FIELDS Investigation for Solar Probe Plus; and 80NSSC24K0272, issued through the Heliophysics Supporting Research Program.

\section*{Declaration of interests}
The authors report no conflict of interest.

%=========
\appendix
%=========

%===============================================
\section{Derivation of the gyrokinetic equation}
\label{app:gyrokinetic-derivation}
%===============================================

In this appendix, we detail the derivation of the gyrokinetic equation \eqref{eq:gyrokinetic-fluct}.
After setting up the gyroaveraged second-order balance (\S\ref{app:A-start}), we state some useful identities (\S\ref{app:A-identities}).
The derivation then proceeds in three steps: we substitute the particular response and eliminate the first-order equilibrium correction using the first-order equilibrium balance (\S\ref{app:A-particular}), and treat the gyroangle-dependent part of the Boltzmann response (\S\ref{app:A-Boltzmann}), before collecting the terms that survive gyroaveraging and expressing them in guiding-center variables (\S\ref{app:A-assembly}).

%-----------------------------
\subsection{Starting point}
\label{app:A-start}
%-----------------------------

We first express the Boltzmann equation in the gyrovariables $\left( \Rs, w_\parallel, \mu_s, \vartheta, t \right)$ and then take its gyroaverage at fixed guiding center.
Equation~\eqref{eq:Boltzmann} becomes
\begin{equation}
\label{eq:app-a-full-kinetic}
    \pd{f_s}{t} + \dot{\Rs} \cdot \pd{f_s}{\Rs}
    + \dot{w}_\parallel \pd{f_s}{w_\parallel}
    + \dot{\mu}_s \pd{f_s}{\mu_s}
    + \dot{\vartheta} \pd{f_s}{\vartheta}
    = \mathcal{C}^{\rm eff} \left[ f_s \right],
\end{equation}
where each derivative fixes the other gyrovariables, and the overdots include both equilibrium and fluctuating motion.
For any coordinate $z$, the chain rule separates these contributions as
\begin{equation}
    \dot z = \mathcal{L}_{\rm eq} z + \delta \boldsymbol{a}_s \cdot \pd{z}{\boldsymbol{w}},
    \qquad
    \delta \boldsymbol{a}_s \doteq \delta \boldsymbol{a}_{1s} + \delta \boldsymbol{a}_{2s},
\end{equation}
where $\delta \boldsymbol{a}_{1s}$ and $\delta \boldsymbol{a}_{2s}$ are the first- and second-order fluctuating accelerations \eqref{eq:first-fluct-acceleration} and \eqref{eq:second-fluct-acceleration}, and where, with $\boldsymbol{v} = \boldsymbol{u}_{0s} + \boldsymbol{w}$, the derivative along equilibrium characteristics is
\begin{equation}
\label{eq:app-a-particle-operator}
    \mathcal{L}_{\rm eq} \doteq \pd{}{t}
    + \boldsymbol{v} \cdot \bnabla
    + \left[ \frac{q_s}{m_s}\left( \boldsymbol{E}_0 + \frac{\boldsymbol{v}}{c}\times\boldsymbol{B}_0 \right) + \boldsymbol{g}
    - \boldsymbol{v} \cdot \bnabla \boldsymbol{u}_{0s} \right]
    \cdot \pd{}{\boldsymbol{w}}.
\end{equation}
As stated in §\ref{subsec:derivatives}, derivatives with respect to $\boldsymbol{w}$ in the particle identities still fix $\boldsymbol{r}$ and include the implicit dependence through $\Rs$.
Expressing the equilibrium distribution at the guiding center,
\begin{equation}
    F_{0s}(\boldsymbol{r}) = F_{0s}(\Rs) - \boldsymbol{\rho}_s \cdot \pd{F_{0s}}{\Rs} + \mathcal{O} \left( \epsilon^2 F_{0s} \right)
\end{equation}
with $\boldsymbol{\rho}_s = \Rs - \boldsymbol{r}$, generates a gyroangle-dependent first-order piece, which we combine with $F_{1s}$ into
\begin{equation}
\label{app-eq:a:F1}
    \widehat{F}_{1s} \doteq F_{1s} - \boldsymbol{\rho}_s \cdot \pd{F_{0s}}{\Rs}.
\end{equation}
Gyroaveraging the fluctuating balances \eqref{eq:Boltzmann1-fluct} and \eqref{eq:Boltzmann2-fluct}, with $F_{0s}$ re-expressed at the guiding center through \eqref{app-eq:a:F1}, gives the second-order fluctuating balance in the species frame:
\begin{equation}
\label{eq:app-a-start}
    \Ringavg{
    \mathcal{L}_{\rm eq} \delta f_{1s}
    + \delta \boldsymbol{a}_s \cdot \pd{F_{0s}}{\boldsymbol{w}}
    + \delta \boldsymbol{a}_{1s} \cdot
    \pd{\left( \widehat{F}_{1s} + \delta f_{1s} \right)}{\boldsymbol{w}}
    } 
    =
    \Ringavg{ \mathcal{C}^{\rm eff} \left[ \delta f_{1s} \right] }
    + \mathcal{O} \left( \epsilon^3 \absOmega{s} F_{0s} \right).
\end{equation}
We omit the turbulent mean of the quadratic fluctuation term because it is third order, viz.,
\begin{equation}
    \Ringavg{ \turbavg{ \delta \boldsymbol{a}_{1s} \cdot
    \pd{\delta f_{1s}}{\boldsymbol{w}} } }
    = \mathcal{O} \left( \epsilon^3 \absOmega{s} F_{0s} \right),
\end{equation}
while gyroangle periodicity gives
\begin{equation}
    \Ringavg{ \Omega_s \left( \Rs \right) \left. \pd{\delta f_{1s}}{\vartheta} \right|_{\Rs, w_\parallel, \mu_s} }
    = \Ringavg{ \Omega_s \left( \Rs \right) \left. \pd{\delta f_{2s}}{\vartheta} \right|_{\Rs, w_\parallel, \mu_s} }
    = 0.
\end{equation}
Equation~\eqref{eq:app-a-start} is our starting point.
Our goal is to rewrite it as the gyrokinetic equation \eqref{eq:gyrokinetic-fluct}, which involves only the gyroangle-independent response $h_s$, the gyroaveraged potential $\Ringavg{\chi_s}$ and $F_{0s}$.

%-----------------------------
\subsection{Useful identities}
\label{app:A-identities}
%-----------------------------

We introduce the phase-space Poisson bracket.
For two quantities $a$ and $b$, we define
\begin{equation}
\label{eq:app-a-bracket}
    \left\{ a, b \right\}
    = \pd{a}{\boldsymbol{w}} \cdot \bnabla b
    - \bnabla a \cdot \pd{b}{\boldsymbol{w}}
    - \left( \Omega_s \vecb + \bnabla \times \boldsymbol{u}_{0s} \right) \cdot
    \left( \pd{a}{\boldsymbol{w}} \times \pd{b}{\boldsymbol{w}} \right),
\end{equation}
which measures the phase-space advection of $b$ along the characteristics of $a$.
As in \S\ref{subsec:derivatives}, $\bnabla$ denotes the gradient with respect to the particle position $\boldsymbol{r}$, here taken at fixed $\boldsymbol{w}$.
The term proportional to $\Omega_s \vecb$ describes gyromotion, while the flow-vorticity term arises from measuring velocity relative to the spatially varying equilibrium flow.
For any first-order function $a$ and the equilibrium distribution $F_{0s}$, the derivative along equilibrium characteristics satisfies the Leibniz rule through second order:
\begin{equation}
\label{eq:app-a-bracket-transport}
    \mathcal{L}_{\rm eq} \left\{ a, F_{0s} \right\}
    = \left\{ \mathcal{L}_{\rm eq} a, F_{0s} \right\}
    + \left\{ a, \mathcal{L}_{\rm eq} F_{0s} \right\}
    + \mathcal{O} \left( \epsilon^2 \frac{ a F_{0s}}{\rho_s^2} \right),
\end{equation}
where we have used both Maxwell--Faraday's law and $\Div{\boldsymbol{B}_0} = 0$.
We also use the following identity, which combines the fluctuating force with the derivative along equilibrium characteristics of the vector-potential part of the particular response \eqref{eq:particular-response}:
\begin{equation}
\label{eq:app-a-commutator}
    \delta \boldsymbol{a}_s \cdot \pd{F_{0s}}{\boldsymbol{w}}
    + \frac{q_s}{m_s c} \mathcal{L}_{\rm eq}
    \left( \delta \boldsymbol{A} \cdot \pd{F_{0s}}{\boldsymbol{w}} \right)
    - \frac{q_s \delta \boldsymbol{A}}{m_s c} \cdot
    \pd{\left( \mathcal{L}_{\rm eq} F_{0s} \right)}{\boldsymbol{w}}
    = \frac{q_s}{m_s} \left\{ \chi_s, F_{0s} \right\},
\end{equation}
where the convected derivative of $\delta \boldsymbol{A}$ cancels between the force and the vector-potential response.
This identity does not rely on the specific form of $F_{0s}$, and holds with $F_{0s}$ replaced by any equilibrium phase-space function, such as $\widehat{F}_{1s}$.

Finally, for a first-order gyroangle-independent function $G(\Rs, w_\parallel, \mu_s, t)$, we use the following gyroaverage identities, valid through second order:
\begin{subequations}
\label{eq:app-a-mean-transport}
\begin{align}
    \label{eq:app-a-mean-transport-linear}
    \Ringavg{\mathcal{L}_{\rm eq} G}
    &= \left[ \pd{}{t}
    + \left( \boldsymbol{u}_{0s} + w_\parallel \vecb + \boldsymbol{v}_{{\rm d}s} \right) \cdot \pd{}{\Rs}
    + \frac{\vecb \cdot \boldsymbol{F}_s}{m_s} \pd{}{w_\parallel} \right] G
    + \Ringavg{\mathcal{L}_{\rm eq} \mu_s} \pd{G}{\mu_s},
    \\
    \label{eq:app-a-mean-transport-bracket}
    \Ringavg{\left\{ G, F_{0s} \right\}}
    &= \left\{ G, F_{0s} \right\}_{\Rs},
    \\
    \label{eq:app-a-mean-transport-nonlinear}
    \Ringavg{\delta \boldsymbol{a}_{1s} \cdot \pd{G}{\boldsymbol{w}}}
    &= \Ringavg{\boldsymbol{v}_{\chi s}} \cdot \pd{G}{\Rs},
\end{align}
\end{subequations}
where we evaluate the equilibrium coefficients at the guiding centre $\Rs$.
The first two identities follow from the chain rule and the phase-space Poisson bracket \eqref{eq:app-a-bracket}, using
\begin{equation}
\label{eq:app-a-wperp-average}
    \Ringavg{w_{\perp i} w_{\perp j}} = \frac{w_\perp^2}{2} \left( \delta_{ij} - b_i b_j \right),
\end{equation}
and give the force, equilibrium drift, and guiding-center bracket defined in \eqref{eq:effective-force-gk}, \eqref{eq:drift-eq}, and \eqref{eq:Poisson-bracket}, respectively.

The third identity follows from the dependence of $G$ on $\boldsymbol{w}$ at fixed particle position.
Since $\Rs = \boldsymbol{r} + \boldsymbol{w} \times \vecb / \Omega_s$, $w_\parallel = \boldsymbol{w} \cdot \vecb$ and $\mu_s = m_s w_\perp^2 / 2B_0$, the chain rule gives, for any vector $\boldsymbol{a}$,
\begin{equation}
\label{eq:app-a-velocity-chain-rule}
    \boldsymbol{a} \cdot \left. \pd{G}{\boldsymbol{w}} \right|_{\boldsymbol{r}}
    = \frac{\boldsymbol{a} \times \vecb}{\Omega_s} \cdot \pd{G}{\Rs}
    + \left( \boldsymbol{a} \cdot \vecb \right) \pd{G}{w_\parallel}
    + \frac{m_s \, \boldsymbol{a} \cdot \boldsymbol{w}_\perp}{B_0} \pd{G}{\mu_s}.
\end{equation}
For $\boldsymbol{a} = \delta \boldsymbol{a}_{1s}$, we use $\boldsymbol{w} \times (\bnabla \times \delta \boldsymbol{A}) = \bnabla (\boldsymbol{w} \cdot \delta \boldsymbol{A}) - (\boldsymbol{w} \cdot \bnabla) \delta \boldsymbol{A}$ in \eqref{eq:first-fluct-acceleration} to write
\begin{equation}
\label{eq:app-a-fluct-acceleration}
    \delta \boldsymbol{a}_{1s}
    = - \frac{q_s}{m_s} \bnabla \chi_s
    - \frac{q_s}{m_s c} \left( \boldsymbol{w}_\perp \cdot \bnabla \right) \delta \boldsymbol{A}
    + \mathcal{O} \left( \epsilon^2 \absOmega{s} \vth{s} \right).
\end{equation}
For any function $f(\boldsymbol{r})$ of particle position only, the chain rule \eqref{eq:gyroangle-chain-rule} gives $\left( \boldsymbol{w}_\perp \cdot \bnabla \right) f = - \Omega_s \, \partial f / \partial \vartheta |_{\Rs}$, whose gyroaverage vanishes.
With this property, the gyroaverages needed in \eqref{eq:app-a-velocity-chain-rule} are
\begin{subequations}
\label{eq:app-a-acceleration-averages}
\begin{align}
    \Ringavg{\delta \boldsymbol{a}_{1s}}
    &= -\frac{q_s}{m_s}\pd{\Ringavg{\chi_s}}{\Rs}
    + \mathcal{O}\!\left(\epsilon^2 \absOmega{s} \vth{s}\right),
    \\
    \Ringavg{\boldsymbol{w}_\perp \cdot \delta \boldsymbol{a}_{1s}}
    &= \mathcal{O}\!\left(\epsilon^2 \absOmega{s} \vth{s}^2\right).
\end{align}
\end{subequations}
The last result follows because the two contributions from \eqref{eq:app-a-fluct-acceleration}, after integration by parts in $\vartheta$, are both proportional to $\Ringavg{(\vecb \times \boldsymbol{w}_\perp) \cdot \delta \boldsymbol{A}}$ and cancel.
Substituting \eqref{eq:app-a-acceleration-averages} into \eqref{eq:app-a-velocity-chain-rule}, the parallel term is third order, the magnetic-moment term vanishes through second order, and the perpendicular term gives
\begin{equation}
    \frac{\Ringavg{\delta \boldsymbol{a}_{1s}} \times \vecb}{\Omega_s}
    = \frac{c}{B_0} \vecb \times \pd{\Ringavg{\chi_s}}{\Rs}
    = \Ringavg{\boldsymbol{v}_{\chi s}},
\end{equation}
by \eqref{eq:drift-fluct}, which is \eqref{eq:app-a-mean-transport-nonlinear}.

%-----------------------------
\subsection{Particular response and elimination of $\widehat{F}_{1s}$}
\label{app:A-particular}
%-----------------------------

We now substitute the particular response \eqref{eq:particular-response}, $\delta f_{1s} = h_s + \delta f_{1s}^{\rm Boltz} + (q_s \delta \boldsymbol{A} / m_s c) \cdot \partial F_{0s} / \partial \boldsymbol{w}$, into \eqref{eq:app-a-start} and use \eqref{eq:app-a-commutator} to combine the vector-potential response with the force on $F_{0s}$.
The balance \eqref{eq:app-a-start} becomes
\begin{equation}
\label{eq:app-a-step1}
\begin{aligned}
    &\Ringavg{
    \mathcal{L}_{\rm eq} \left( h_s + \delta f_{1s}^{\rm Boltz} \right)
    + \frac{q_s}{m_s} \left\{ \chi_s, F_{0s} \right\}
    + \frac{q_s \delta \boldsymbol{A}}{m_s c} \cdot \pd{\left( \mathcal{L}_{\rm eq} F_{0s} \right)}{\boldsymbol{w}} + \delta \boldsymbol{a}_{1s} \cdot \pd{\left( \widehat{F}_{1s} + \delta f_{1s} \right)}{\boldsymbol{w}}} \\
    &= \Ringavg{ \mathcal{C}^{\rm eff} \left[ \delta f_{1s} \right] }.
\end{aligned}
\end{equation}
The first-order equilibrium correction $\widehat{F}_{1s}$ still appears in the last term.
To eliminate it, we use \eqref{eq:app-a-commutator} with $F_{0s}$ replaced by $\widehat{F}_{1s}$ to rewrite its fluctuating-force contribution through second order:
\begin{equation}
\label{eq:app-a-F1-force}
    \delta \boldsymbol{a}_{1s} \cdot \pd{\widehat{F}_{1s}}{\boldsymbol{w}}
    = \frac{q_s}{m_s} \left\{ \chi_s, \widehat{F}_{1s} \right\}
    - \mathcal{L}_{\rm eq} \left( \frac{q_s \delta \boldsymbol{A}}{m_s c} \cdot \pd{\widehat{F}_{1s}}{\boldsymbol{w}} \right)
    + \frac{q_s \delta \boldsymbol{A}}{m_s c} \cdot \pd{\left( \mathcal{L}_{\rm eq} \widehat{F}_{1s} \right)}{\boldsymbol{w}},
\end{equation}
where the derivative along equilibrium characteristics in the second term on the right has zero gyroaverage through second order by gyroangle periodicity.
Writing the first-order equilibrium balance \eqref{eq:Boltzmann1-eq} with the particle operator \eqref{eq:app-a-particle-operator} gives, through first order,
\begin{align}
\label{eq:app-a-equilibrium-operators}
    \mathcal{L}_{\rm eq} F_{0s} &= \mathcal{C}^{\rm eff} \left[ F_{0s} \right] + \Omega_s \pd{\widehat{F}_{1s}}{\vartheta},
    &
    \mathcal{L}_{\rm eq} \widehat{F}_{1s} &= - \Omega_s \pd{\widehat{F}_{1s}}{\vartheta}.
\end{align}
Adding these relations gives, to the same order,
\begin{equation}
\label{eq:app-a-equilibrium-sum}
    \mathcal{L}_{\rm eq} \left( F_{0s} + \widehat{F}_{1s} \right) = \mathcal{C}^{\rm eff} \left[ F_{0s} \right].
\end{equation}
Substituting \eqref{eq:app-a-F1-force} into \eqref{eq:app-a-step1}, the two vector-potential terms combine into $(q_s \delta \boldsymbol{A} / m_s c) \cdot \partial \mathcal{L}_{\rm eq} ( F_{0s} + \widehat{F}_{1s} ) / \partial \boldsymbol{w}$, which \eqref{eq:app-a-equilibrium-sum} reduces to $(q_s \delta \boldsymbol{A} / m_s c) \cdot \partial \mathcal{C}^{\rm eff} [ F_{0s} ] / \partial \boldsymbol{w}$.
Moving this term to the right-hand side, the balance becomes
\begin{equation}
\label{eq:app-a-step2}
\begin{aligned}
    &\Ringavg{
    \mathcal{L}_{\rm eq} \left( h_s + \delta f_{1s}^{\rm Boltz} \right)
    + \frac{q_s}{m_s} \left\{ \chi_s, F_{0s} \right\} + \frac{q_s}{m_s} \left\{ \chi_s, \widehat{F}_{1s} \right\}
    + \delta \boldsymbol{a}_{1s} \cdot \pd{\delta f_{1s}}{\boldsymbol{w}}
    } \\
    &\qquad = \Ringavg{ \mathcal{C}^{\rm eff} \left[ \delta f_{1s} \right]
    - \frac{q_s \delta \boldsymbol{A}}{m_s c} \cdot \pd{\mathcal{C}^{\rm eff} \left[ F_{0s} \right]}{\boldsymbol{w}} }.
\end{aligned}
\end{equation}

%-----------------------------
\subsection{Gyroangle-dependent Boltzmann response}
\label{app:A-Boltzmann}
%-----------------------------

For the Boltzmann part of the particular response \eqref{eq:particular-response}, we write $\bar{\chi}_s = \chi_s - \Ringavg{\chi_s}$ for the gyroangle-dependent part of the gyrokinetic potential.
Splitting accordingly $\delta f_{1s}^{\rm Boltz} = - q_s ( \Ringavg{\chi_s} + \bar{\chi}_s ) F_{0s} / \TperpEff$ and $\{ \chi_s, F_{0s} \} = \{ \Ringavg{\chi_s}, F_{0s} \} + \{ \bar{\chi}_s, F_{0s} \}$, the linear terms on the left-hand side of \eqref{eq:app-a-step2} separate into two groups:
\begin{equation}
\label{eq:app-a-split}
\begin{aligned}
    &\Ringavg{
    \mathcal{L}_{\rm eq} \left( h_s + \delta f_{1s}^{\rm Boltz} \right)
    + \frac{q_s}{m_s} \left\{ \chi_s, F_{0s} \right\} + \frac{q_s}{m_s} \left\{ \chi_s, \widehat{F}_{1s} \right\} } \\
    &\qquad = \Ringavg{
    \mathcal{L}_{\rm eq} \left( h_s - \frac{q_s \Ringavg{\chi_s}}{\TperpEff} F_{0s} \right)
    + \frac{q_s}{m_s} \left\{ \Ringavg{\chi_s}, F_{0s} \right\} } \\
    &\qquad\quad + \Ringavg{
    - \mathcal{L}_{\rm eq} \left( \frac{q_s \bar{\chi}_s}{\TperpEff} F_{0s} \right)
    + \frac{q_s}{m_s} \left( \left\{ \bar{\chi}_s, F_{0s} \right\}
    + \left\{ \chi_s, \widehat{F}_{1s} \right\} \right) }.
\end{aligned}
\end{equation}
The first group on the right-hand side of \eqref{eq:app-a-split} involves only the gyroangle-independent quantities $h_s$, $\Ringavg{\chi_s}$ and $F_{0s}$, and already has the form of the gyrokinetic equation.
The second collects the gyroangle-dependent potential $\bar{\chi}_s$ and the first-order correction $\widehat{F}_{1s}$, and we now show that it reduces to a collisional contribution.
The bracket identity \eqref{eq:app-a-bracket-transport} and integration by parts in $\vartheta$ combine the oscillating response with the two force terms into a derivative with respect to $\mu_s$.
Substituting the equilibrium balance \eqref{eq:app-a-equilibrium-sum} then gives, through second order,
\begin{equation}
\label{eq:app-a-combined-cancellation}
\begin{aligned}
    &\Ringavg{
    - \mathcal{L}_{\rm eq}
    \left( \frac{q_s \bar{\chi}_s}{\TperpEff} F_{0s} \right)
    + \frac{q_s}{m_s} \left( \left\{ \bar{\chi}_s, F_{0s} \right\}
    + \left\{ \chi_s, \widehat{F}_{1s} \right\} \right)
    } \\
    &\qquad = \frac{q_s}{B_0} \pd{}{\mu_s}
    \Ringavg{ \bar{\chi}_s \mathcal{L}_{\rm eq}
    \left( F_{0s} + \widehat{F}_{1s} \right) } \\
    & \qquad = \frac{q_s}{B_0} \pd{}{\mu_s}
    \Ringavg{ \bar{\chi}_s \mathcal{C}^{\rm eff} \left[ F_{0s} \right] },
\end{aligned}
\end{equation}
where $B_0$ and $\Omega_s$ in the angular brackets are evaluated at $\Rs$.
The second group is therefore a collisional and source contribution.
Combining it with the vector-potential correction and the fluctuating collision and source response on the right-hand side of \eqref{eq:app-a-step2} defines the effective gyrokinetic collision and source term:
\begin{equation}
\label{eq:app-a-effective-source}
    \Ringavg{ \mathcal{C}_{\rm gk}^{\rm eff} \left[ \delta f_{1s} \right] }
    \doteq
    \Ringavg{ \mathcal{C}^{\rm eff} \left[ \delta f_{1s} \right]
    - \frac{q_s \delta \boldsymbol{A}}{m_s c} \cdot \pd{\mathcal{C}^{\rm eff} \left[ F_{0s} \right]}{\boldsymbol{w}}
    }
    - \frac{q_s}{B_0} \pd{}{\mu_s}\Ringavg{ \bar{\chi}_s \mathcal{C}^{\rm eff} \left[ F_{0s} \right] },
\end{equation}
which collects the collision and source contributions retained in \eqref{eq:gyrokinetic-fluct}.
Our focus is on the turbulent cascade and its interaction with the prescribed equilibrium, so we leave the detailed collision and source mechanisms unspecified, subject to the equilibrium balances.
Keeping the first group of \eqref{eq:app-a-split} on the left-hand side, the balance \eqref{eq:app-a-step2} reduces to
\begin{equation}
\label{eq:app-a-before-assembly}
    \Ringavg{
    \mathcal{L}_{\rm eq} \left( h_s - \frac{q_s \Ringavg{\chi_s}}{\TperpEff} F_{0s} \right)
    + \frac{q_s}{m_s} \left\{ \Ringavg{\chi_s}, F_{0s} \right\}
    + \delta \boldsymbol{a}_{1s} \cdot \pd{\delta f_{1s}}{\boldsymbol{w}}
    }
    = \Ringavg{\mathcal{C}_{\rm gk}^{\rm eff}[\delta f_{1s}]}.
\end{equation}

%-----------------------------------------------
\subsection{Assembling the gyrokinetic equation}
\label{app:A-assembly}
%-----------------------------------------------

The final step is to convert the three terms on the left-hand side of \eqref{eq:app-a-before-assembly}, namely the equilibrium evolution, the linear drive and the nonlinear interaction, into guiding-center variables using the gyroaverages \eqref{eq:app-a-mean-transport}.

Unlike the characteristic derivative \eqref{eq:gk-characteristic-derivative}, the first identity \eqref{eq:app-a-mean-transport-linear} contains a magnetic-moment derivative.
Differentiating $\mu_s$ \eqref{eq:magnetic-moment} along the equilibrium characteristics gives
\begin{equation}
\label{eq:app-a-mu-dot}
    \Ringavg{\mathcal{L}_{\rm eq}\mu_s}
    = -\mu_s \left( \boldsymbol{u}_{0s}\cdot\bnabla\ln B_0
    +\bnabla\cdot\boldsymbol{u}_{0s}
    -\vecb\vecb:\bnabla\boldsymbol{u}_{0s} \right)
    +\mathcal{O}\left(\epsilon^2\absOmega{s}\mu_s\right).
\end{equation}
Using $\Div{\boldsymbol{B}_0} = 0$ and $\vecb \cdot (\boldsymbol{u}_{0s} \cdot \bnabla \vecb) = 0$, the parallel projection of the induction term reads
\begin{equation}
\label{eq:app-a-faraday-projection}
    \vecb \cdot \bnabla \times \left( \boldsymbol{u}_{0s} \times \boldsymbol{B}_0 \right)
    = - B_0 \left( \boldsymbol{u}_{0s} \cdot \bnabla \ln B_0
    + \bnabla \cdot \boldsymbol{u}_{0s}
    - \vecb\vecb : \bnabla \boldsymbol{u}_{0s} \right).
\end{equation}
At leading order, stationary Faraday's law \eqref{eq:Maxwell-Faraday} gives $\bnabla\times(\boldsymbol{u}_{0s}\times\boldsymbol{B}_0)=\boldsymbol{0}$ (\S\ref{subsec2:EquilibriumForces}, since $u_{\parallel s}\vecb \times \boldsymbol{B}_0 = \boldsymbol{0}$), so the bracket in \eqref{eq:app-a-mu-dot} vanishes and
\begin{equation}
    \Ringavg{\mathcal{L}_{\rm eq}\mu_s} = \mathcal{O}\left(\epsilon^2 \absOmega{s} \mu_s\right).
\end{equation}
Hence $\Ringavg{\mathcal{L}_{\rm eq}\mu_s}\,\partial G/\partial\mu_s$ is third order for a first-order $G$, and the last term of \eqref{eq:app-a-mean-transport-linear} drops out.

For the nonlinear term, we substitute $\delta f_{1s} = h_s + \delta f_{1s}^{\rm p}$, differentiate at fixed particle position, and integrate by parts in $\vartheta$.
The mixed derivatives of $F_{0s}$ commute, so the particular-response contribution vanishes, and \eqref{eq:app-a-mean-transport-nonlinear} with $G = h_s$ gives
\begin{equation}
\label{eq:app-a-nonlinear-term}
    \Ringavg{\delta \boldsymbol{a}_{1s} \cdot \pd{\delta f_{1s}}{\boldsymbol{w}}}
    = \Ringavg{\boldsymbol{v}_{\chi s}} \cdot \pd{h_s}{\Rs}.
\end{equation}
Since $\Ringavg{\boldsymbol{v}_{\chi s}} \cdot \partial \Ringavg{\chi_s} / \partial \Rs = 0$, and gradients of $F_{0s}/\TperpEff$ are of order $1/L$, this term can be rewritten through second order as
\begin{equation}
\label{eq:app-a-nonlinear-completion}
    \Ringavg{\boldsymbol{v}_{\chi s}} \cdot \pd{h_s}{\Rs}
    = \Ringavg{\boldsymbol{v}_{\chi s}} \cdot \pd{}{\Rs} \left( h_s - \frac{q_s \Ringavg{\chi_s}}{\TperpEff} F_{0s} \right),
\end{equation}
so that the fluctuating drift acts on the same combination as the equilibrium terms, and completes the characteristic derivative \eqref{eq:gk-characteristic-derivative}.

Applying \eqref{eq:app-a-mean-transport-linear} with $G = h_s - q_s \Ringavg{\chi_s} F_{0s}/\TperpEff$ to the first term of \eqref{eq:app-a-before-assembly}, \eqref{eq:app-a-mean-transport-bracket} with $G = \Ringavg{\chi_s}$ to the second, and \eqref{eq:app-a-nonlinear-completion} to the third, we finally obtain
\begin{equation}
\label{eq:app-a-final}
    \dt{} \left( h_s - \frac{q_s \Ringavg{\chi_s}}{\TperpEff} F_{0s} \right)
    = - \frac{q_s}{m_s} \left\{ \Ringavg{\chi_s}, F_{0s} \right\}_{\Rs}
    + \Ringavg{\mathcal{C}_{\rm gk}^{\rm eff}[\delta f_{1s}]}.
\end{equation}
This is the gyrokinetic equation \eqref{eq:gyrokinetic-fluct}, with the characteristic derivative defined in \eqref{eq:gk-characteristic-derivative}.

%============================
\section{Free-energy balance}
\label{app:free-energy}
%============================

In this appendix, we derive the free-energy balance of the gyrokinetic system \eqref{eq:gyrokinetic-fluct}--\eqref{eq:GK-field-equations} (\S\ref{app:B-derivation}), and recover the balances of \citet{Kunz_2018} and \citet{Abel_2013} in the appropriate limits (\S\ref{app:B-checks}).
We apply only the perpendicular average of \S\ref{subsec:small-scale-avg}, at fixed time, so that the balance holds at each instant rather than on average over the turbulent timescales.
Under this average, divergences of fluctuating quantities varying on the scale $l_\perp$ reduce to boundary terms, which become derivatives on the equilibrium scale $L$ \citep[equations~A11--A12]{Squire_2026}.

%-------------------------------------------------
\subsection{Derivation of the free-energy balance}
\label{app:B-derivation}
%-------------------------------------------------

We first introduce the augmented non-adiabatic response,
\begin{equation}
\label{eq:app-b-htilde}
    \tilde h_s \doteq h_s + \frac{q_s \DeltaEff F_{0s}}{\TperpEff} \Ringavg{\chi_s},
\end{equation}
which reduces to $h_s$ for an isotropic equilibrium.
Expressed in energy units, this becomes
\begin{equation}
\label{eq:energy-multiplier}
    \delta \mathcal{E}_s \doteq \frac{\TparaEff}{F_{0s}} \tilde h_s - q_s \Ringavg{\chi_s}.
\end{equation}
Physically, $\TparaEff \tilde h_s / F_{0s}$ is the change in parallel energy that turns $F_{0s}$ into $F_{0s} + \tilde h_s$, and $\delta \mathcal{E}_s$ is this change minus the potential energy $q_s \Ringavg{\chi_s}$ of the gyrocenter.
In these units, the gyrokinetic equation \eqref{eq:gyrokinetic-fluct} evolves $(F_{0s} / \TparaEff) \delta \mathcal{E}_s$.
Weighting the perturbed distribution $\tilde h_s$ by the energy $\delta \mathcal{E}_s$ that it carries, integrating over velocities, and averaging over the perpendicular plane gives the free-energy density
\begin{equation}
\label{eq:app-b:free-energy}
    W \doteq \frac{1}{2} \sum_s \intw \perpavg{ \delta \mathcal{E}_s \tilde h_s }.
\end{equation}
For an isotropic Maxwellian, $\tilde h_s = h_s$, and \eqref{eq:app-b:free-energy} reduces to the standard free energy [see, e.g., equation (3.3) of \citealt{Adkins_2026c}].
We assume that the effective temperatures are finite and non-zero, and that velocity moments can be differentiated and integrated by parts with vanishing velocity-space boundary terms.
Throughout, we retain terms to third order in $\epsilon$.

We multiply \eqref{eq:gyrokinetic-fluct} by $\TparaEff \tilde h_s / F_{0s}$, the factor appearing in \eqref{eq:app-b:free-energy}.
The product rule for the characteristic derivative \eqref{eq:gk-characteristic-derivative} gives
\begin{equation}
\label{eq:app-b-product}
    \begin{aligned}
    \frac{\TparaEff}{F_{0s}} \tilde h_s \,
    \dt{} \left( \frac{F_{0s}}{\TparaEff} \delta \mathcal{E}_s \right)
    =& \frac{1}{2} \dt{} \left( \frac{\TparaEff}{F_{0s}} \tilde h_s^2
    - \frac{F_{0s}}{\TparaEff} q_s^2 \Ringavg{ \chi_s }^2 \right)
    - \frac{q_s F_{0s}}{\TparaEff} \delta \mathcal{E}_s \dt{\Ringavg{ \chi_s }} \\
    &+ \frac{\delta \mathcal{E}_s^2}{2} \dt{} \left( \frac{F_{0s}}{\TparaEff} \right).
    \end{aligned}
\end{equation}
The first term on the right-hand side is the evolution of a quadratic form along the characteristics, the second pairs the kinetic response with the evolution of the potential, and the third arises because $F_{0s} / \TparaEff$ varies along the characteristics.

We start with the partial time derivatives, taken at fixed $(\Rs, w_\parallel, \mu_s)$.
Under the perpendicular average, the time derivative of $\Ringavg{\chi_s}$ in the second term of \eqref{eq:app-b-product} can be moved onto $\delta \mathcal{E}_s$, as we now show.
Since the equilibrium is stationary, the time derivative commutes with the gyroaverage, and we multiply $(F_{0s} / \TparaEff) \delta \mathcal{E}_s = h_s - q_s \Ringavg{\chi_s} F_{0s} / \TperpEff$ by $q_s \, \partial \Ringavg{\chi_s} / \partial t$.
In the term containing $h_s$, the perpendicular average allows the gyroaverage to be moved to particle position [equation~(2.25) of \citealt{Adkins_2026c}],
\begin{equation}
\label{eq:app-b-transfer}
    \perpavg{ \intw h_s \pd{\Ringavg{ \chi_s }}{t} }
    = \perpavg{ \intw \ringavg{ h_s \pd{\chi_s}{t} } },
\end{equation}
where, at fixed $(\boldsymbol{r}, \boldsymbol{w})$, we write $h_s = \delta f_{1s} - \delta f_{1s}^{\rm p}$ using \eqref{eq:particular-response}.
For the $\delta f_{1s}$ part, quasineutrality \eqref{eq:GK-quasineutrality} removes the contribution from $\delta \phi$, and, since $\chi_s = \delta\phi - (\boldsymbol{u}_{0s} + \boldsymbol{w}) \cdot \delta\boldsymbol{A}/c$, the velocity moment is the current $\delta \boldsymbol{J}$.
Ampère's law \eqref{eq:GK-Ampere-Law} and integration by parts in the perpendicular plane give
\begin{equation}
\label{eq:app-b-ampere-pair}
    \perpavg{ \delta\boldsymbol{J} \cdot \pd{\delta\boldsymbol{A}}{t} }
    = \frac{c}{8\pi} \pd{}{t} \perpavg{ |\delta\boldsymbol{B}|^2 }
    = \perpavg{ \delta\boldsymbol{A} \cdot \pd{\delta\boldsymbol{J}}{t} },
\end{equation}
and therefore
\begin{equation}
\label{eq:app-b-current-pair}
\begin{split}
    \sum_s q_s \perpavg{ \intw \ringavg{ \delta f_{1s} \pd{\chi_s}{t} } }
    &= - \frac{1}{c} \perpavg{ \delta\boldsymbol{J} \cdot \pd{\delta\boldsymbol{A}}{t} } \\
    &= - \frac{1}{c} \perpavg{ \delta\boldsymbol{A} \cdot \pd{\delta\boldsymbol{J}}{t} } \\
    &= \sum_s q_s \perpavg{ \intw \ringavg{ \chi_s \pd{\delta f_{1s}}{t} } }.
\end{split}
\end{equation}
The Boltzmann part of $\delta f_{1s}^{\rm p}$ and the term $- q_s \Ringavg{\chi_s} F_{0s} / \TperpEff$ give $\chi_s \, \partial \chi_s / \partial t$ and $\Ringavg{\chi_s} \, \partial \Ringavg{\chi_s} / \partial t$, which are symmetric.
The remaining, vector-potential, part of $\delta f_{1s}^{\rm p}$ becomes symmetric after integration by parts in velocity, since $\partial \chi_s / \partial \boldsymbol{w} = - \delta\boldsymbol{A}/c$ at fixed particle position:
\begin{equation}
\label{eq:app-b-vector-pair}
    \intw \pd{\chi_s}{t} \, \delta\boldsymbol{A} \cdot \pd{F_{0s}}{\boldsymbol{w}}
    = \frac{n_{0s}}{2c} \pd{|\delta\boldsymbol{A}|^2}{t} 
    = \intw \chi_s \pd{\delta\boldsymbol{A}}{t} \cdot \pd{F_{0s}}{\boldsymbol{w}}.
\end{equation}
Collecting these contributions, we obtain
\begin{equation}
\label{eq:app-b-field-pair}
    \sum_s \intw \frac{q_s F_{0s}}{\TparaEff}
    \perpavg{ \delta \mathcal{E}_s \pd{\Ringavg{ \chi_s }}{t} }
    = \sum_s \intw \frac{q_s F_{0s}}{\TparaEff}
    \perpavg{ \Ringavg{ \chi_s } \pd{\delta \mathcal{E}_s}{t} },
\end{equation}
with which the partial time derivatives in \eqref{eq:app-b-product} combine into $\partial W / \partial t$.

We now derive the free-energy flux.
The remaining part of the characteristic derivative advects the quadratic form in the first term of \eqref{eq:app-b-product}, and therefore yields a phase-space divergence.
With the velocity measure $\dd^3 \boldsymbol{w} = (2 \pi B_0 / m_s) \, \dd \mu_s \, \dd w_\parallel$, the equilibrium flow conserves phase volume: since $\Div{(B_0 \vecb)} = 0$ and, by \eqref{eq:effective-force-gk}, $\partial (\vecb \cdot \boldsymbol{F}_s / m_s) / \partial w_\parallel = - \vecb\vecb : \bnabla \boldsymbol{u}_{0s}$,
\begin{equation}
\label{eq:app-b-liouville}
    \pd{}{\Rs} \cdot \left[ B_0 \left( \boldsymbol{u}_{0s} + w_\parallel \vecb \right) \right]
    + \pd{}{w_\parallel} \left( B_0 \frac{\vecb \cdot \boldsymbol{F}_s}{m_s} \right)
    = - \vecb \cdot \bnabla \times \left( \boldsymbol{u}_{0s} \times \boldsymbol{B}_0 \right) = 0,
\end{equation}
by the stationary induction constraint \eqref{eq:app-a-faraday-projection}.
The drifts $\boldsymbol{v}_{{\rm d}s}$ and $\Ringavg{\boldsymbol{v}_{\chi s}}$ carry the quadratic form across the field at speeds of order $\epsilon \vth{s}$, so the slow divergence of that flux is of fourth order, and only the transport by $\boldsymbol{u}_{0s} + w_\parallel \vecb$ survives.
The bracket in \eqref{eq:gyrokinetic-fluct}, multiplied by $q_s \Ringavg{\chi_s}$, contributes a further divergence.
Integrating by parts in $w_\parallel$ with $\partial F_{0s} / \partial w_\parallel = - m_s w_\parallel F_{0s} / \TparaEff$, we find
\begin{equation}
\label{eq:app-b-potential-square}
    -\frac{q_s^2}{2 m_s} \intw \perpavg{ \left\{ \Ringavg{ \chi_s }^2, F_{0s} \right\}_{\Rs} }
    = -\bnabla \cdot \left( \vecb \intw \frac{w_\parallel F_{0s}}{2 \TparaEff}
    q_s^2 \perpavg{ \Ringavg{ \chi_s }^2 } \right),
\end{equation}
which cancels the parallel streaming of the term quadratic in the gyrokinetic potential.
Parallel streaming therefore transports only $\TparaEff \tilde h_s^2 / 2 F_{0s}$, while the species flow advects the whole quadratic form, which, by \eqref{eq:energy-multiplier}, splits as
\begin{equation}
\label{eq:app-b-advective-split}
    \frac{\TparaEff}{2 F_{0s}} \tilde h_s^2 - \frac{F_{0s}}{2 \TparaEff} q_s^2 \Ringavg{ \chi_s }^2
    = \frac{1}{2} \delta \mathcal{E}_s \tilde h_s + \frac{q_s F_{0s}}{2 \TparaEff} \delta \mathcal{E}_s \Ringavg{ \chi_s }.
\end{equation}
Of this advective flux, we keep in $\boldsymbol{\Gamma}$ the first part, which advects the free-energy density \eqref{eq:app-b:free-energy} with the species flow, and move the divergence of the second to the right-hand side.
The free-energy flux is therefore
\begin{equation}
\label{eq:flux}
    \boldsymbol{\Gamma} \doteq \frac{1}{2} \sum_s \intw
    \perpavg{ \boldsymbol{u}_{0s} \, \delta \mathcal{E}_s \tilde h_s
    + w_\parallel \vecb \, \frac{\TparaEff}{F_{0s}} \tilde h_s^2 },
\end{equation}
which consists of the advection of the free energy by the species flow and its transport along the field by parallel streaming.

We now derive the injection of free energy by turbulent transport.
It comes from the terms that pair $\delta \mathcal{E}_s$ with the advection of $\Ringavg{\chi_s}$ in \eqref{eq:app-b-product} and with the bracket in \eqref{eq:gyrokinetic-fluct}.
The fluctuating drift does not advect $\Ringavg{\chi_s}$, since $\Ringavg{\boldsymbol{v}_{\chi s}} \cdot \partial \Ringavg{\chi_s} / \partial \Rs = 0$, while its advection by $\boldsymbol{u}_{0s}$ gives the first two lines of \eqref{eq:deformation-work} below.
Using \eqref{eq:Poisson-bracket}, $\partial F_{0s} / \partial w_\parallel = - m_s w_\parallel F_{0s} / \TparaEff$, and $\partial \Ringavg{\chi_s} / \partial w_\parallel = - \Ringavg{\delta A_\parallel} / c$ on the leading gyro-orbit at fixed $(\Rs, \mu_s)$, the parallel streaming of $\Ringavg{\chi_s}$ combines with the part of the bracket proportional to $\partial F_{0s} / \partial w_\parallel$:
\begin{equation}
\label{eq:app-b-bracket-combination}
    \begin{aligned}
    &\frac{q_s F_{0s}}{\TparaEff} \delta \mathcal{E}_s \left[ \left( w_\parallel \vecb + \boldsymbol{v}_{{\rm d}s} \right) \cdot \pd{\Ringavg{\chi_s}}{\Rs} + \frac{\vecb \cdot \boldsymbol{F}_s}{m_s} \pd{\Ringavg{\chi_s}}{w_\parallel} \right]
    - \delta \mathcal{E}_s \frac{q_s}{m_s} \left\{ \Ringavg{\chi_s}, F_{0s} \right\}_{\Rs} \\
    &\qquad = \frac{q_s F_{0s}}{\TparaEff} \delta \mathcal{E}_s \left[ \boldsymbol{v}_{{\rm d}s} - w_\parallel \left( \vecb_s^\star - \vecb \right) \right] \cdot \pd{\Ringavg{\chi_s}}{\Rs}
    - \frac{q_s \Ringavg{\delta A_\parallel}}{m_s c} \frac{F_{0s}}{\TparaEff} \delta \mathcal{E}_s \, \vecb \cdot \boldsymbol{F}_s \\
    &\qquad\quad - \delta \mathcal{E}_s \left( \Ringavg{\boldsymbol{v}_{\chi s}} - \frac{q_s \Ringavg{\delta A_\parallel}}{m_s c} \vecb \right) \cdot \pd{F_{0s}}{\Rs},
    \end{aligned}
\end{equation}
up to corrections of relative order $\epsilon$ from replacing $\vecb_s^\star$ by $\vecb$ in $\vecb_s^\star \cdot \partial F_{0s} / \partial \Rs$.
By \eqref{eq:gk-geometric-direction}, $\Omega_s \vecb_s^\star \times \vecb = ( \Curl{\boldsymbol{u}_{0s}} ) \times \vecb + w_\parallel \bkappa$, so that
\begin{equation}
\label{eq:app-b-effective-drift}
    \boldsymbol{v}_{{\rm d}s} - w_\parallel \left( \vecb_s^\star - \vecb \right)
    = \frac{\left( \boldsymbol{F}_s + m_s \Omega_s w_\parallel \vecb_s^\star \times \vecb \right) \times \vecb}{m_s \Omega_s},
\end{equation}
in which the correction cancels the curvature force $- m_s w_\parallel^2 \bkappa$ contained in $\boldsymbol{F}_s$.
Since $q_s / m_s \Omega_s = c / B_0$, the first term on the right-hand side of \eqref{eq:app-b-bracket-combination} is $(F_{0s}/\TparaEff) \delta \mathcal{E}_s \Ringavg{\boldsymbol{v}_{\chi s}} \cdot ( \boldsymbol{F}_s + m_s \Omega_s w_\parallel \vecb_s^\star \times \vecb )$, by \eqref{eq:drift-fluct}.
After averaging, the right-hand side of \eqref{eq:app-b-bracket-combination} therefore becomes $\boldsymbol{\Gamma}_s^{\rm turb} \cdot [ \boldsymbol{F}_s + m_s \Omega_s w_\parallel \vecb_s^\star \times \vecb - \TparaEff \, \partial \ln F_{0s} / \partial \Rs ]$, where
\begin{equation}
\label{eq:app-b-turbulent-flux}
    \boldsymbol{\Gamma}_s^{\rm turb} \doteq \frac{F_{0s}}{\TparaEff}
    \perpavg{ \delta \mathcal{E}_s \left( \Ringavg{ \boldsymbol{v}_{\chi s} }
    - \frac{q_s}{m_s c} \Ringavg{ \delta A_\parallel } \vecb \right) }
\end{equation}
is the velocity-resolved turbulent flux of the kinetic perturbation, carried across the field by the fluctuating drift and along it through the parallel vector potential.
Its parallel part does no work against $m_s \Omega_s w_\parallel \vecb_s^\star \times \vecb$, which is perpendicular to $\vecb$.

Collecting all terms gives the averaged free-energy balance
\begin{equation}
\label{eq:balance}
    \pd{W}{t} + \bnabla \cdot \boldsymbol{\Gamma}
    = Q_{\rm eq} + Q_{\rm coll},
\end{equation}
where the work done by the equilibrium is
\begin{equation}
\label{eq:deformation-work}
    \begin{aligned}
        Q_{\rm eq} = \sum_s \intw \Bigg\{ &
    \frac{q_s}{2} \perpavg{ \boldsymbol{u}_{0s} \cdot \left( \frac{F_{0s} \delta \mathcal{E}_s}{\TparaEff} \pd{\Ringavg{ \chi_s }}{\Rs}
    - \Ringavg{ \chi_s } \pd{}{\Rs} \frac{F_{0s} \delta \mathcal{E}_s}{\TparaEff} \right) } \\
    &- \frac{q_s F_{0s}}{2 \TparaEff} \perpavg{ \delta \mathcal{E}_s \Ringavg{\chi_s} } \, \vecb\vecb : \bnabla \boldsymbol{u}_{0s} \\
    &+ \boldsymbol{\Gamma}_s^{\rm turb} \cdot
    \left[ \boldsymbol{F}_s + m_s \Omega_s w_\parallel \vecb_s^\star \times \vecb
    - \TparaEff \pd{\ln F_{0s}}{\Rs} \right] \\
    &- \frac{\perpavg{ \delta \mathcal{E}_s^2 }}{2}
    \left[ \left( \boldsymbol{u}_{0s} + w_\parallel \vecb \right) \cdot \pd{}{\Rs}
    + \frac{\boldsymbol{F}_s \cdot \vecb}{m_s} \pd{}{w_\parallel} \right]
    \frac{F_{0s}}{\TparaEff} \Bigg\}.
    \end{aligned}
\end{equation}

Each line of \eqref{eq:deformation-work} involves a gradient of the equilibrium, of its flow, or the support that maintains it, so that $Q_{\rm eq}$ vanishes in a homogeneous plasma moving at a uniform velocity. The first line is the work done by the species flow through the potential.
It results from the advection of $\Ringavg{\chi_s}$ by $\boldsymbol{u}_{0s}$.
Being antisymmetric in $F_{0s} \delta \mathcal{E}_s / \TparaEff$ and $\Ringavg{\chi_s}$, it cancels for a uniform flow common to all species, and survives only through the relative flows of the species and the shear of the flow on the scale $L$. For instance, in a rotating tokamak, this shear contribution gives the flow-shear drive by the turbulent stresses (see \S\ref{app:B-checks}). The second line couples the field part of $W$, i.e., the cross term $\delta \mathcal{E}_s \Ringavg{\chi_s}$ in \eqref{eq:app-b:free-energy}, to the parallel strain $\vecb\vecb : \bnabla \boldsymbol{u}_{0s}$ of the flow, which is non-zero when the flow accelerates or decelerates along the field. The third line is the injection of free energy by turbulent transport.
By \eqref{eq:app-b-effective-drift}, the force acting on the turbulent flux is
\begin{equation}
\begin{split}
\label{eq:app-b-effective-force}
    \boldsymbol{F}_s + m_s \Omega_s w_\parallel \vecb_s^\star \times \vecb
    =& \, q_s E_{0\parallel} \vecb + m_s \boldsymbol{g} - \mu_s \pd{B_0}{\Rs} \\
    &- m_s \boldsymbol{u}_{0s} \cdot \pd{\boldsymbol{u}_{0s}}{\Rs}
    - m_s w_\parallel \left[ \pd{u_{\parallel s}}{\Rs} + \left( \Curl{\vecb} \right) \times \boldsymbol{u}_{0s} \right],
\end{split}
\end{equation}
which consists of the parallel electric field, gravity, the mirror force, and the inertial and Coriolis-like forces of the flow --- the curvature force has cancelled.
Free energy is injected when $\boldsymbol{\Gamma}_s^{\rm turb}$ runs along these forces or down the gradients of $F_{0s}$.
For a Maxwellian in a homogeneous field, only the gradients remain, and this line reduces to the familiar injection by the particle and heat fluxes [see, e.g., equation (3.15) of \citealt{Adkins_2026c}]. The fourth and last line accounts for the variation of the prescribed equilibrium along its own orbits.
As a fluctuation is carried along an orbit, for instance towards lower density in an expanding flux tube, the weight $F_{0s} / \TparaEff$ changes, and so does its free energy.
This term vanishes when $F_{0s} / \TparaEff$ is constant along the orbits, as in the homogeneous slab and for the rotating Maxwellian of \S\ref{subsec:AxisymmetricTokamak}. Finally, collisions and the source maintaining the equilibrium contribute
\begin{equation}
\label{eq:collision-work}
    Q_{\rm coll} = \sum_s \intw
    \perpavg{ \frac{\TparaEff}{F_{0s}} \tilde h_s
    \Ringavg{ \mathcal{C}_{\rm gk}^{\rm eff} [ \delta f_{1s} ] } }.
\end{equation}
For a general $F_{0s}$, the Boltzmann $H$ theorem alone does not fix the sign of $Q_{\rm coll}$, and the source may also supply or remove free energy.

%------------------------------
\subsection{Consistency checks}
\label{app:B-checks}
%------------------------------

We consider a uniform magnetic field and a homogeneous gyrotropic equilibrium $F_{0s}$ that is even in $w_\parallel$.
With no equilibrium flow or forces $Q_{\rm eq} =0$, and no collisions or support $Q_{\rm coll} = 0$, \eqref{eq:balance} reduces to
\begin{equation}
    \pd{W}{t} + \bnabla \cdot \boldsymbol{\Gamma} = 0
\end{equation}
where the free-energy density and flux are given by
\begin{subequations}
\label{eq:app-b-kunz}
\begin{align}
    W &= \frac{1}{2} \sum_s \intw \perpavg{ \frac{\TparaEff}{F_{0s}} \tilde h_s^2 - q_s \Ringavg{\chi_s} \tilde h_s },
    \\
    \boldsymbol{\Gamma} &= \vecb \sum_s \intw \frac{w_\parallel \TparaEff}{2 F_{0s}} \perpavg{ \tilde h_s^2 }.
\end{align}
\end{subequations}
The parallel flux need not vanish locally, but its divergence integrates to zero over a periodic volume $V$, so that the volume integral of the free energy is conserved.
This is the invariant of \citet[equations~4.8--4.9]{Kunz_2018} without interspecies drifts, including pressure anisotropy and finite-Larmor-radius effects.

%-----------------------------------
\subsubsection{Axisymmetric tokamak}

We now take the rotating-tokamak (Maxwellian) limit of \S\ref{subsec:AxisymmetricTokamak}.
The species share the toroidal flow $\boldsymbol{u} = \Omega_\zeta(\psi) R^2 \bnabla \zeta$, both effective temperatures reduce to $T_s$, meaning that $\tilde h_s = h_s$.
Denoting the average over the closed magnetic surface $\psi$ by $\langle \dots \rangle_\psi$, taken after the perpendicular average, quasineutrality and Ampère's law give
\begin{equation}
    \langle W \rangle_\psi = \left\langle \perpavg{ \sum_s \intw \frac{T_s}{2 F_{0s}}
    \ringavg{ \delta f_{1s}^2 } + \frac{ \left\vert \delta \boldsymbol{B} \right\vert^2 }{8 \pi} }
    \right\rangle_\psi.
\end{equation}
Since both $\boldsymbol{u}$ and $\vecb$ are tangent to the magnetic surface, the flux has no surface-averaged divergence, and the collisional term reduces to the Landau dissipation, the sustaining source doing no work at this order:
\begin{subequations}
\label{eq:app-b-abel}
\begin{align}
\label{eq:app-b-abel-flux}
    \left\langle \bnabla \cdot \boldsymbol{\Gamma} \right\rangle_\psi &= 0,
    \\
\label{eq:app-b-abel-coll}
    \left\langle Q_{\rm coll} \right\rangle_\psi &= \sum_s \left\langle \perpavg{ \intw \ringavg{ \frac{T_s h_s}{F_{0s}} \mathcal{C}_L [ h_s ] } } \right\rangle_\psi,
\end{align}
where $\mathcal{C}_L$ is the linearized Landau operator.
In \eqref{eq:deformation-work}, the second line vanishes since $\vecb\vecb : \bnabla \boldsymbol{u} = 0$, and the fourth since $F_{0s} / T_s$ depends only on $\psi$ and $\varepsilon_s$, which the leading-order orbit conserves.
The third line gives the profile terms and the parallel and mean-flow parts of the radial flux of toroidal angular momentum, while the first gives its perpendicular part, through the difference $\boldsymbol{u}(\Rs) - \boldsymbol{u}(\boldsymbol{r})$ on transferring the gyroaverage to particle position, together with the magnetic and current stresses \citep[Appendix~F.4]{Abel_2013}.
We thus obtain
\begin{align}
\label{eq:app-b-abel-balance}
    \left\langle Q_{\rm eq} \right\rangle_\psi
    = &- \sum_s \left\langle \perpavg{ \intw \left[ T_s \frac{\mathrm{d} \ln N_s}{\mathrm{d} \psi}
    + \left( \varepsilon_s - \frac{3}{2} T_s \right) \frac{\mathrm{d} \ln T_s}{\mathrm{d} \psi} \right]
    \ringavg{ h_s \boldsymbol{v}_{\chi s} } \cdot \bnabla \psi } \right\rangle_\psi \nonumber \\
    &- \frac{\mathrm{d}\Omega_\zeta}{\mathrm{d}\psi} \left\langle \perpavg{ R^2 \bnabla \zeta \cdot \left[
    \sum_s m_s \intw \ringavg{ \boldsymbol{v} h_s \boldsymbol{v}_{\chi s} }
    - \frac{\delta \boldsymbol{B} \delta \boldsymbol{B}}{4 \pi}
    - \frac{\delta \boldsymbol{A} \delta \boldsymbol{J}}{c}
    \right] \cdot \bnabla \psi } \right\rangle_\psi,
\end{align}
\end{subequations}
where $\boldsymbol{v} = \boldsymbol{u} + \boldsymbol{w}$ is the particle velocity in the laboratory frame.
The flux-surface average of \eqref{eq:balance},
\begin{equation}
    \pd{\langle W \rangle_\psi}{t} = \langle Q_{\rm eq} \rangle_\psi + \langle Q_{\rm coll} \rangle_\psi,
\end{equation}
is then the free-energy balance of \citet[equation~222]{Abel_2013}.
We note that the kinetic momentum-flux term in their equation lacks a factor $m_s$, required for dimensional consistency.

%----------------------
\bibliographystyle{jpp}
\bibliography{biblio}
\end{document}